\documentclass[intlimits,twoside,a4paper]{article}

\usepackage[utf8]{inputenc}
\usepackage[eqsecnum]{cmpj3}

\usepackage[version=4]{mhchem}
\usepackage{booktabs}
\usepackage{xcolor}
\usepackage{soul}
\sethlcolor{yellow}

\issue{2026}{29}{4}{43605}
\doinumber{10.5488/CMP.29.43605}

\title[Surface free energy of CsPbBr$_3$]%
{Surface free energy of {CsPbBr$_3$} perovskites from molecular simulations}

\author[T. Demchuk et al.]{
T. Demchuk\orcid{0000-0002-3016-4909}\refaddr{aff1},
A. Stelmakh\orcid{0000-0002-6898-1816}\refaddr{aff3},
M. Kopcha\orcid{0000-0002-3240-3977}\refaddr{aff1},
R. Melnyk\orcid{0000-0002-4031-7497}\refaddr{aff1},
Ya. Patsahan\orcid{0009-0000-2593-027X}\refaddr{aff1},
M.~I.~Bodnarchuk\orcid{0000-0001-6597-3266}\refaddr{aff2,aff3},
M.~V.~Kovalenko\orcid{0000-0002-6396-8938}\refaddr{aff2,aff3},
A. Baumketner\orcid{0000-0003-2726-931X}\refaddr{aff1}\thanks{Corresponding author: \email{andrij@icmp.lviv.ua}}
}

\addresses{
\addr{aff1}
Yukhnovskii Institute for Condensed Matter Physics, National Academy of Sciences of Ukraine, 1~Svientsitskii~Str.,79011, Lviv, Ukraine
\addr{aff2}
Laboratory for Thin Films and Photovoltaics, Empa --- Swiss Federal Laboratories for Materials Science and Technology, Uberlandstrasse 129, CH-8600 D\"ubendorf, Switzerland
\addr{aff3}
Laboratory of Inorganic Chemistry, Department of Chemistry and Applied Biosciences, ETH Z\"urich, Vladimir Prelog Weg 1, CH-8093 Z\"urich, Switzerland
}


\date{Received 14 September 2026; revised 17 November 2026; accepted 19 November 2026; published 30 December 2026}

\begin{document}

\maketitle

\begin{abstract}

We evaluate surface tension constants, $\gamma_{\mathrm{top}}$ and $\gamma_{\mathrm{side}}$, 
for different facets of CsPbBr3 nanocrystals using molecular dynamics and absolute Helmholtz free-energy calculations. Bulk crystals and nonstoichiometric slabs exposing two nonequivalent, CsBr-terminated facets, were studied at several lateral sizes and extrapolated to the thermodynamic limit. The resulting absolute surface free energy constants were found to be in the range of 65--99~$k_{\rm B} T$~nm$^{-2}$ (269--410~mN/m) for both facets. Notably, the difference between $\gamma_{\mathrm{top}}$ and $\gamma_{\mathrm{side}}$ was only about $10^{-2}~k_{\rm B} T$~nm$^{-2}$, which is close to three orders of magnitude smaller than the absolute value. 
Such small differences would require surfaces of gigantic dimensions to achieve appreciable differences in the total free energy, 
suggesting that the surface contribution in finite nanocrystals will always favor cubic geometry.

\printkeywords
\end{abstract}

\section{Introduction}
\label{sec:intro}

The  morphology of crystals grown to a  finite size
reflects the general competition between the  shape-dependent thermodynamics and  the facet-dependent growth kinetics. 
At thermodynamic equilibrium, the surface free energy is the key quantity.  As in other {interfacial phenomena},
 such as droplets  formed on solid surfaces or different surfaces binding to each other,
it determines the equilibrium shape  by the minimum free energy principle~\cite{gibbs}.
 For nanocrystals this entails which facets are exposed and what their size  is.
Under specific synthesis conditions, however, adsorption, passivation, solvent-mediated interactions, and kinetic barriers may modify the relative stability or 
growth rates of different facets and thereby stabilize shapes that  substantially differ  from the equilibrium construction. Such kinetic 
effects have been demonstrated for hydrogenated \ce{TiO2} nanoparticles, adsorbate-covered metal nanoparticles, and quasi-two-dimensional semiconductor nanoplatelets formed through a kinetic growth instability even in materials with nearly isotropic crystal structures \cite{Barnard2004,Barmparis2012,Riedinger2017}. Consequently, the observation of an anisotropic crystal morphology does not by itself demonstrate a strong intrinsic anisotropy of the bare crystal. Separating equilibrium shape selection from environment- and pathway-dependent growth requires quantitative, facet-resolved surface free energies.

Experimental determination of the surface free energies of solids, particularly for high-energy surfaces, remains methodologically challenging, and no universal, reliable, and convenient experimental approach is currently available \cite{Zhu2023}. Computational methods therefore provide one of the few routes to a quantitative description of surface thermodynamics. Thermal atomic motion, anharmonicity, and, where relevant, electronic excitations can affect both the absolute surface free energies and their anisotropy between different facets \cite{Forslund2022}. Multicomponent crystals introduce an additional complication because a surface may be nonstoichiometric, in which case its free energy depends not only on crystallographic orientation but also on surface termination and on the chemical potentials of the excess components. The treatment of polar and nonstoichiometric surfaces in equilibrium-shape calculations for compound semiconductors such as GaN illustrates this dependence explicitly \cite{Li2015}. Absolute free-energy methods based on Einstein reference systems have also been extended to finite crystallites and semiperiodic slab geometries, providing a general route to evaluate facet- and shape-dependent free energies at finite temperature \cite{Pretti2019}.

Lead-halide perovskite nanocrystals provide a particularly exciting case in which these general thermodynamic and kinetic effects are closely intertwined. They have emerged as an important class of semiconductors, combining bright and spectrally narrow emission, a tunable band gap, high absorption coefficients, and relatively simple colloidal synthesis \cite{Protesescu2015}. Among them, fully inorganic \ce{CsPbBr3} nanocrystals are particularly attractive because of their high photoluminescence quantum yields, defect tolerance, and suitability for optoelectronic applications such as light-emitting diodes, photodetectors, and lasers \cite{Pradhan2022Mystery,DeTrizio2023Surface}. At the same time, their ionic nature makes surface chemistry and structural stability key determinants of nanocrystal growth and long-term integrity. Therefore, the nanocrystal surface should  not be regarded as a passive boundary, but as an active region that strongly affects the optical response, colloidal stability, and growth pathways \cite{DeTrizio2023Surface,Stelmakh2021Ligand,FiuzaManeiro2023}.

A central feature of colloidal \ce{CsPbBr3} is a strong dependence of their properties on size, shape, and dimensionality \cite{DeTrizio2023Surface,Sun2016LigandMediated}. In addition to the most common nanocubes, a wide range of morphologies has been reported, including nanorods, nanoplatelets, as well as more complex polyhedral structures \cite{Sun2016LigandMediated,Amador2024TailControl,Jeon2020OrientedAttachment}. Such morphological diversity  is not merely a methodological curiosity: reducing the dimensionality modifies quantum confinement, charge-carrier dynamics, and emission characteristics \cite{Huang2024DBSA,Sun2016LigandMediated}. For this reason, anisotropic \ce{CsPbBr3} nanostructures are especially promising for blue emitters and other applications requiring narrow and tunable optical spectra \cite{Huang2024DBSA}. Ligand-mediated syntheses have shown that dots, cubes, rods, and platelets that are only a few unit cells thick can be reproducibly obtained by varying the acid/amine pair, solvent environment, temperature, and precursor chemistry \cite{Sun2016LigandMediated,Amador2024TailControl,Huang2024DBSA,Frank2024}. In parallel, post-synthetic pathways based on oriented attachment have been shown to transform \ce{CsPbBr3} nanostructures from zero-dimensional building blocks into one- and two-dimensional architectures under appropriately selected solvent conditions \cite{Jeon2020OrientedAttachment}.

The same surface sensitivity that enables morphology control also gives rise to a fundamental mechanistic problem. In \ce{CsPbBr3} nanocrystals, defects are largely localized at the surface or migrate toward it, while the loss of surface ionic pairs or weakly bound ligands can generate vacancies, trap states, and cause rapid degradation of photoluminescence and colloidal stability \cite{DeTrizio2023Surface,FiuzaManeiro2023}. Quantitative nuclear magnetic resonance (NMR) studies have further shown that ligands on the \ce{CsPbBr3} surface are dynamically bound and that the thermodynamics of ligand exchange is sensitive to the chemical nature of the incoming molecules \cite{Smock2018}. Consequently, the surface termination, ligand chemistry, ligand--solvent interactions, and detailed structure of the organic--inorganic interface are central not only to nanocrystal stability but also to understanding how specific morphologies form during growth \cite{DeTrizio2023Surface,Stelmakh2021Ligand}. Experimental studies of cuboidal \ce{CsPbBr3} quantum dots further indicate that a CsBr termination, rather than a \ce{PbBr2} termination, is most consistent with solid-state NMR data \cite{Chen2020NMR}. An additional peculiarity of \ce{CsPbBr3} is that colloidal nanocrystals are often described as cubic in shape, although their atomic structure is typically orthorhombic. This distinction between crystallographic phase and external shape further emphasizes that nanoscale morphology cannot be inferred directly from bulk crystallography \cite{Pradhan2025OrthorhombicCube}.

The current literature indicates that morphology selection in \ce{CsPbBr3} is governed by a subtle interplay of thermodynamic and kinetic factors. On the one hand, ab initio calculations for low-index surfaces of cubic \ce{CsPbBr3} show that nonpolar surfaces are more stable than polar surfaces, and that the CsBr-terminated surface is the most stable under conditions where bulk \ce{CsPbBr3} itself is thermodynamically stable \cite{Yang2021PCCP}. This picture supports the view that the equilibrium crystal shape should tend toward nearly isotropic, cube-like morphologies rather than strongly anisotropic ones. At the same time, a number of experimental and modelling studies indicate that nanoplatelet formation is better explained by kinetic effects, including the competitive nucleation of crystalline and ligand layers, temperature-dependent blocking of broad facets, ligand self-assembly, and selective adsorption on different facets during growth~\cite{Jeon2020OrientedAttachment,Burlakov2020Competitive}. In this case, anisotropy does not arise because of 
different free energy  but because of ligands, solvents, and precursors affecting nonequivalent facets differently during nanocrystal formation.

This mechanistic ambiguity has become even more pronounced with the development of surface-engineering strategies \cite{DeTrizio2023Surface}. Strongly binding ligands, including phosphonic- or sulfonic-acid derivatives, can modify the surface dynamics, suppress the defect formation, and stabilize unusual morphologies, whereas surfactants with controlled tail groups show that the growth direction of facets is determined not only by the ligand headgroups, but also by their packing and by interactions between hydrocarbon chains~\cite{Amador2024TailControl,Huang2024DBSA}. Taken together, these studies show that morphology cannot be understood independently of surface chemistry. At the same time, they indicate that the intrinsic contribution of bare or weakly passivated surface free energies must be established much more rigorously if equilibrium shape selection is to be separated from ligand-mediated growth bias.

In this context, the key question is whether anisotropic growth of \ce{CsPbBr3} nanocrystals can be explained by equilibrium differences between the free energies of nonequivalent crystallographic facets, or whether these differences are too small to account for the experimentally observed rods and platelets. The present work is motivated by this unresolved issue and investigates the surface thermodynamics of \ce{CsPbBr3} by comparing the surface free energies of inequivalent facets. This approach provides a direct means of quantitatively assessing the thermodynamic driving force for anisotropic shape formation and allows equilibrium surface effects to be separated from kinetically controlled growth scenarios. Although the present analysis is focused on \ce{CsPbBr3}, its general formulation can be adapted to other multicomponent crystals with termination-dependent surface stoichiometry.

\section{System models and details of MD simulations}
\label{sec:models}

All molecular-dynamics (MD) simulations reported in this work were performed using the \textsc{GROMACS} package \cite{Abraham2015}. Interatomic interactions were described by a purely non-bonded force field, with parameters taken from \cite{Joung2008} for the \ce{Cs+} and \ce{Br-} ions and from \cite{deAraujo2007} for the \ce{Pb^2+} ion. The selected force-field parameters for pristine \ce{CsPbBr3} nanocrystals and their surfaces were validated in a previous study~\cite{Morad2023}. It should be noted that other force-field parameter sets for \ce{CsPbBr3} nanocrystals are also available in the literature \cite{Pascazio2022FF}.

The bulk reference system was constructed from orthorhombic \ce{CsPbBr3} using an averaged crystal geometry obtained from MD simulations under the target thermodynamic conditions in the NPT ensemble. The equilibrium pressure was established and maintained at 1~bar using the Parrinello--Rahman barostat~\cite{Parrinello1981}. All simulations were carried out at $T=300~\mathrm{K}$, controlled by the stochastic-dynamics integrator, i.e., Langevin dynamics \cite{VanGunsteren1988}. The integration time step was 1~fs. A cutoff radius of 1.2~nm was used for short-range interactions, while long-range contributions from Lennard-Jones and Coulombic interactions were treated using dispersion corrections and the particle-mesh Ewald (PME) method~\cite{Darden1993,Essmann1995}, respectively. After fixing the cell vectors to their NPT-averaged values, equilibrium particle positions were determined by averaging a 100~ns trajectory sampled every 1000 time steps.

Several bulk supercells containing from 320 to 20480 particles were considered in order to quantify the finite-size dependence of the Helmholtz free energy and to extrapolate the bulk free energy per formula unit to the thermodynamic limit.

\begin{figure}[h]
\centering
\includegraphics[scale=0.53]{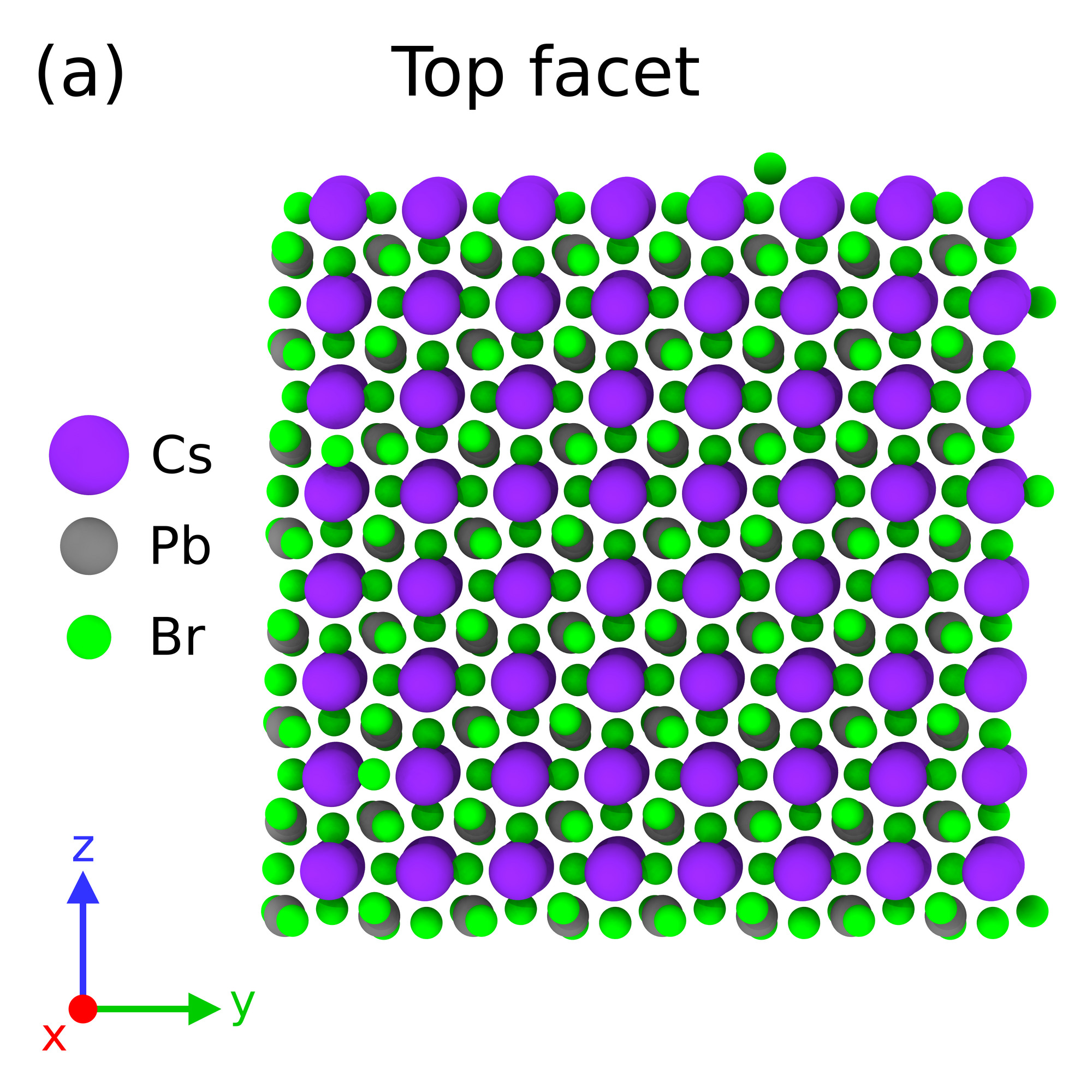}
\includegraphics[scale=0.53]{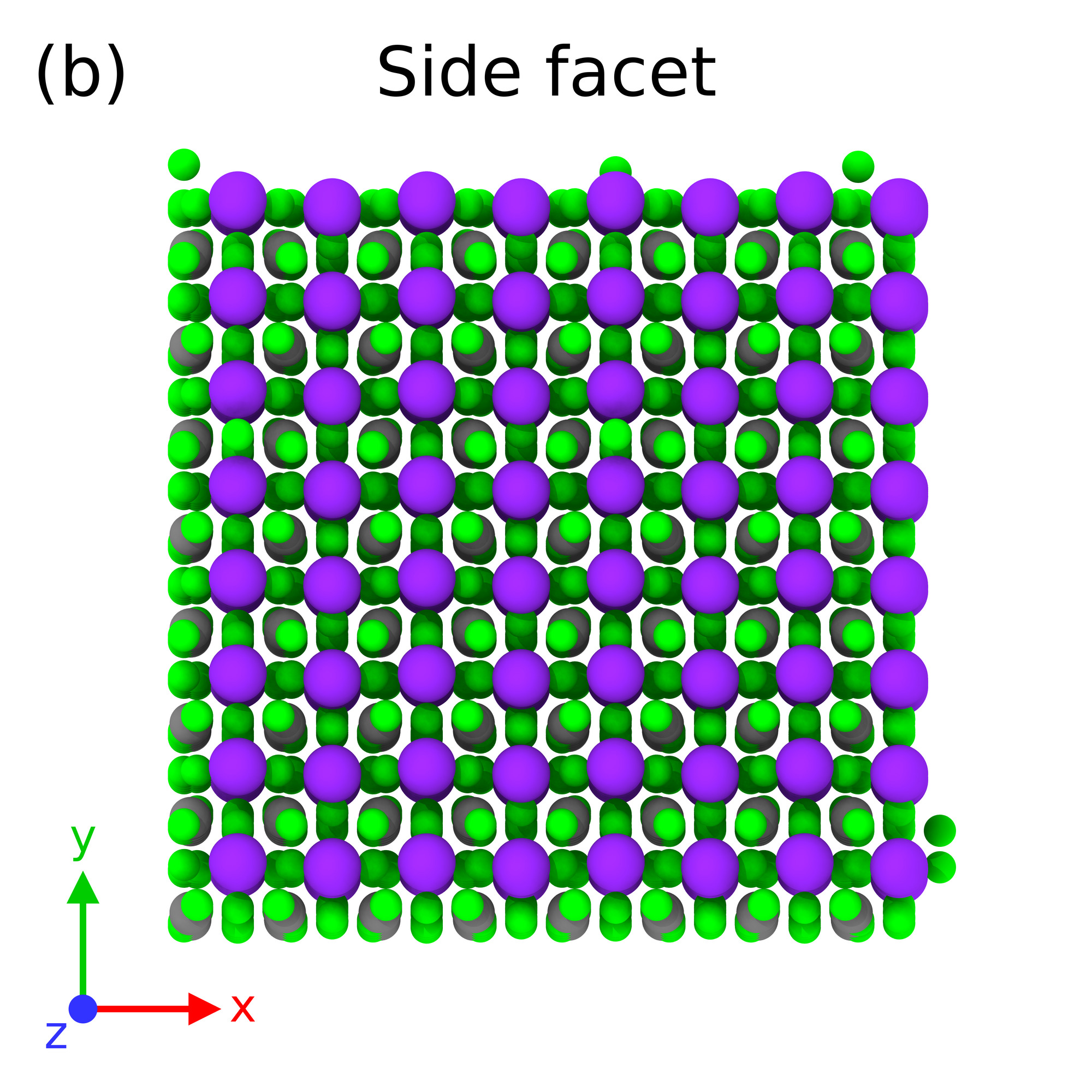}\\
\includegraphics[scale=0.53]{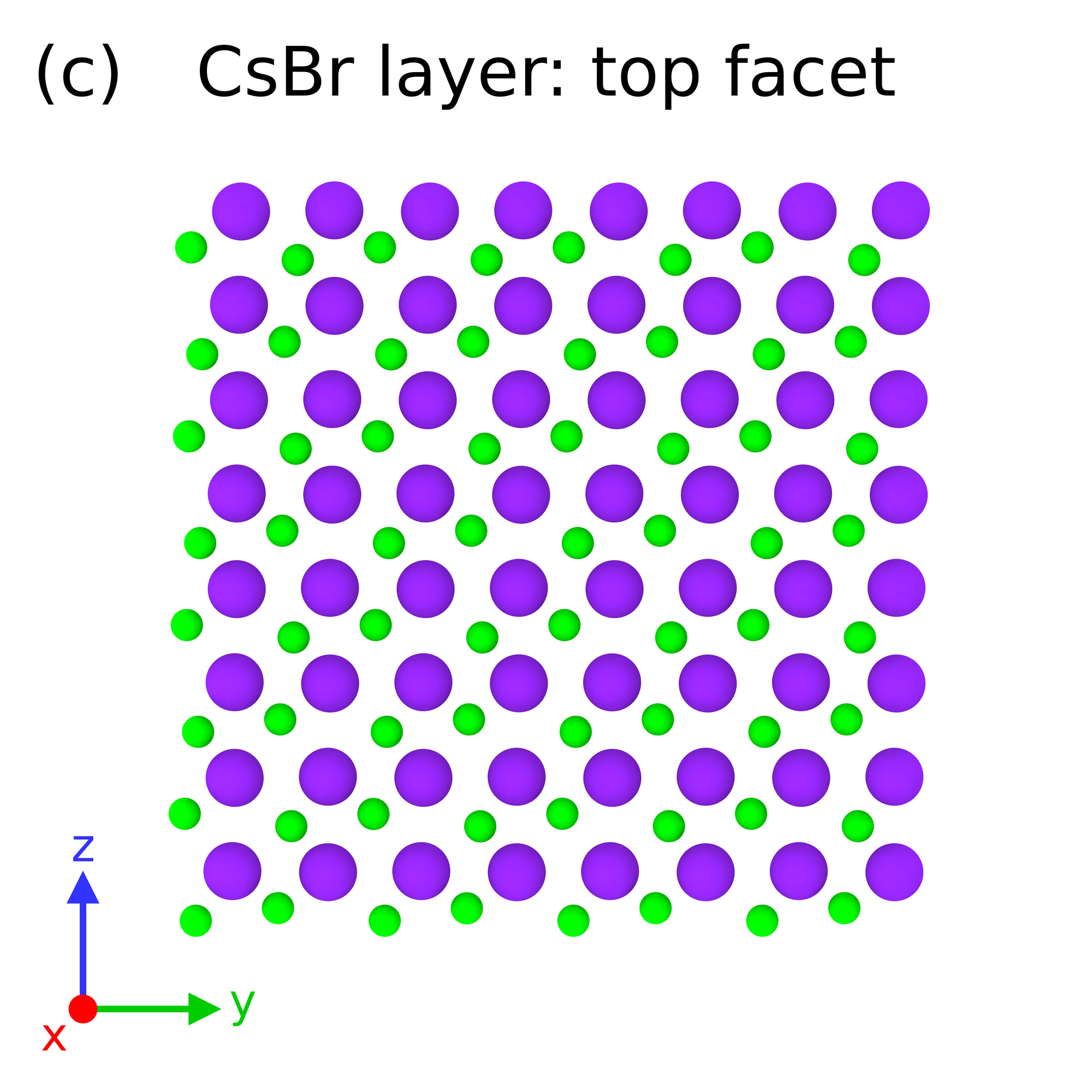}
\includegraphics[scale=0.53]{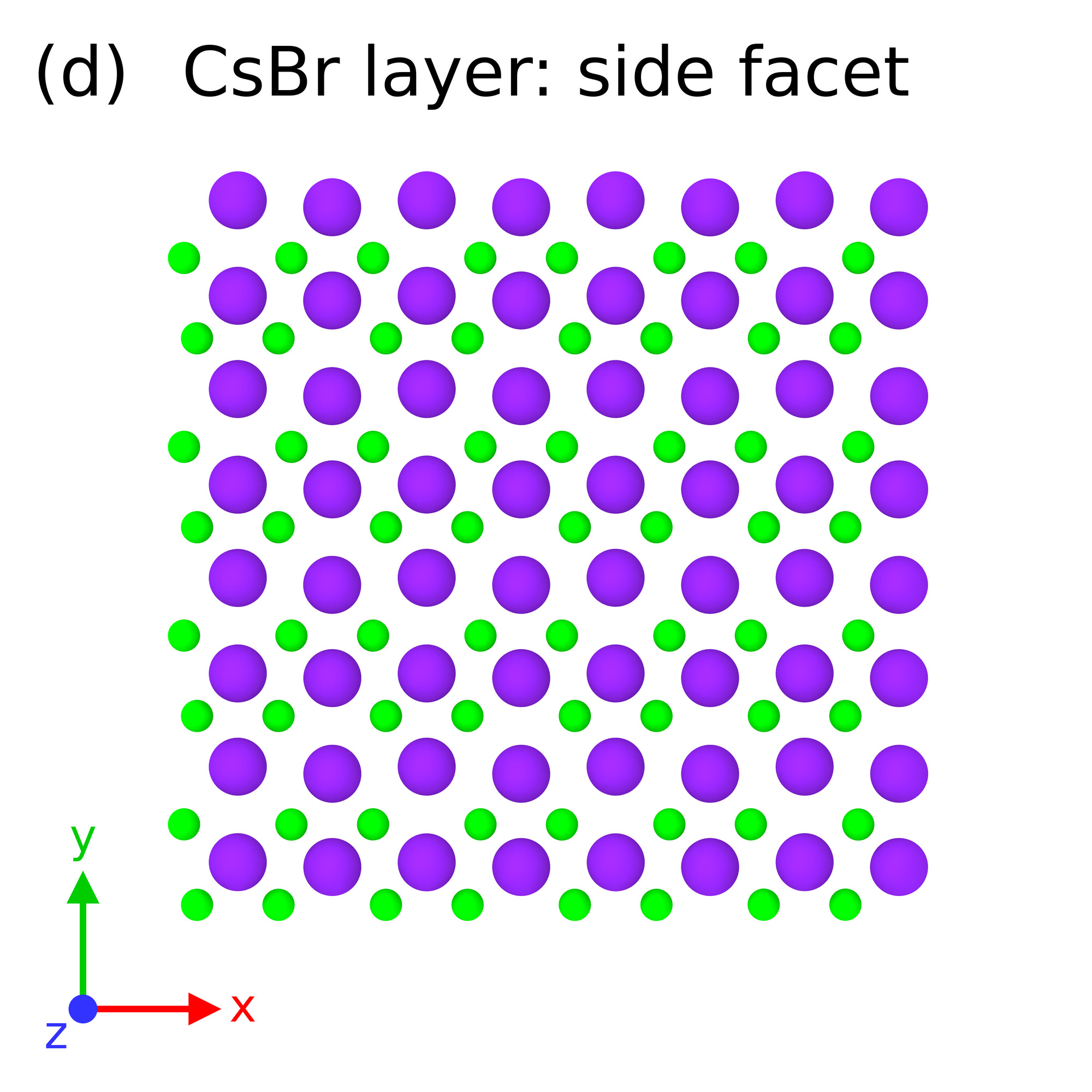}\\
\includegraphics[scale=0.53]{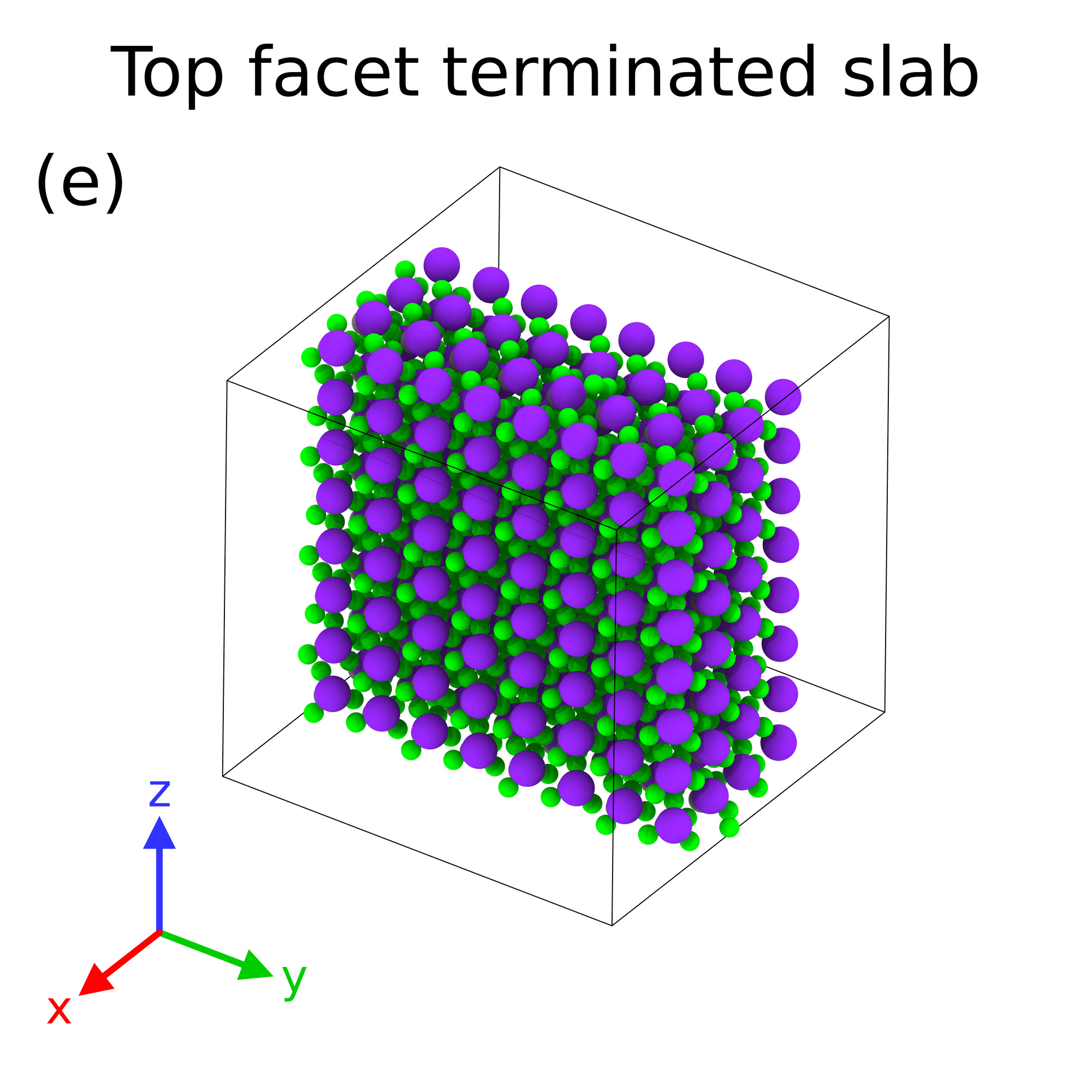}
\includegraphics[scale=0.53]{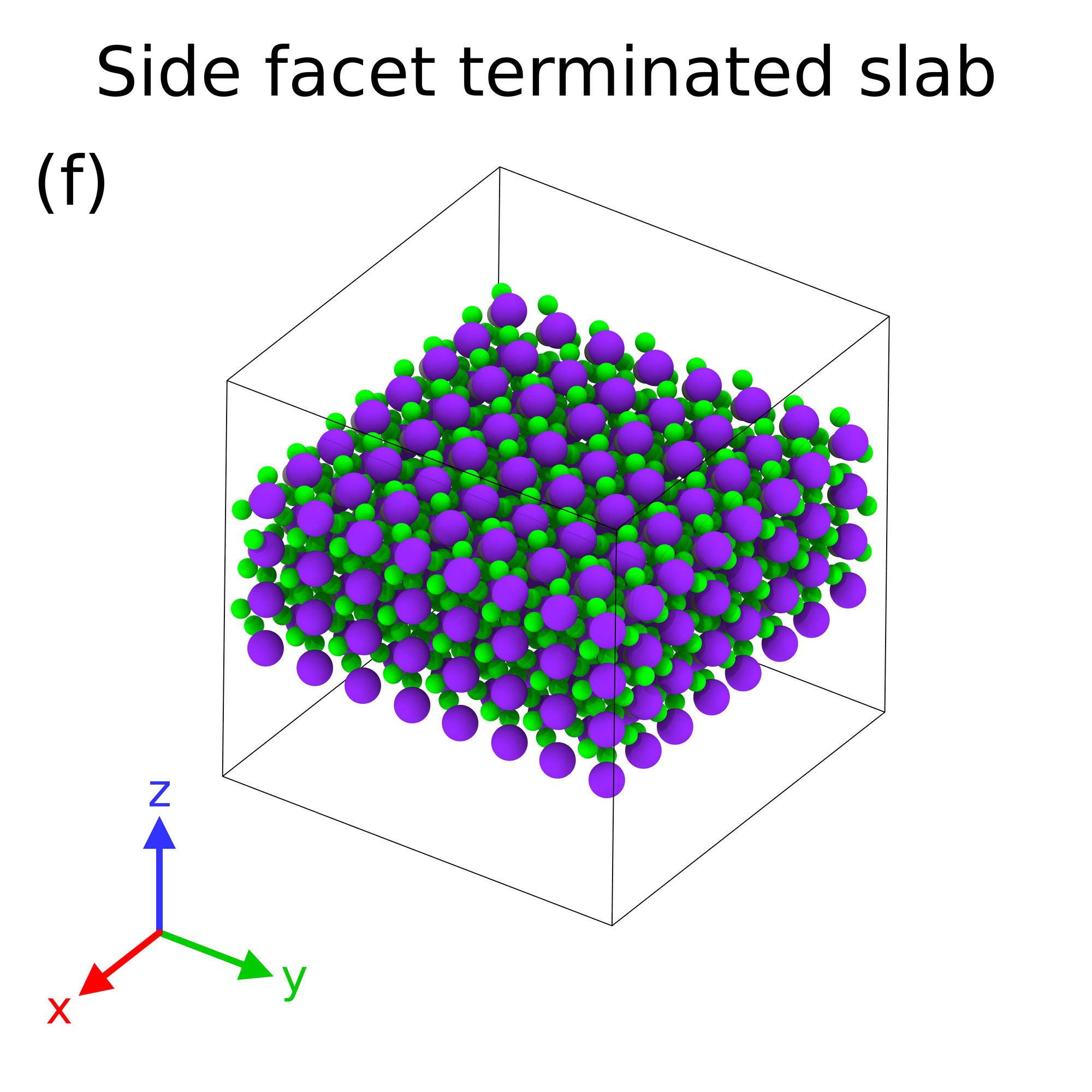}
\caption{(Colour online) Comparison of the structures of the top and side facets of a \ce{CsPbBr3} nanocrystal. Projections along the surface normals of the top (a) and side (b) facets. Corresponding \ce{CsBr} layers shown in isolation for the top (c) and side (d) facets, highlighting their different in-plane atomic arrangements. Oblique views of three-layer, \ce{CsBr}-terminated slabs exposing the top (e) and side (f) facets. Pb atoms are shown in grey, Cs atoms in violet, and Br atoms in green.}
\label{fig:top-side-facets}
\end{figure}

Because of the orthorhombic character of the structure, the crystal forms two classes of surfaces, as follows from our previous studies of surfaces and faceting in \ce{CsPbBr3} nanocrystals \cite{Stelmakh2021Ligand,Stelmakh2024Faceting}. In the present work, we do not revisit this structural assignment, but instead use the same top/side convention as the basis for the free-energy analysis. 
In the simulation coordinate system, the top surfaces are parallel to the $yz$ plane and normal to $x$, whereas the side surfaces are parallel to the $xy$ and $xz$ planes and normal to $z$ and $y$, respectively. The two side orientations are treated as structurally equivalent within this classification. The quantities $\gamma_{\mathrm{top}}$ and $\gamma_{\mathrm{side}}$ refer to these facet classes throughout. Figure~\mbox{\ref{fig:top-side-facets}} shows projections of the nanocrystal along the normals to the top (a) and side (b) facets, together with the corresponding top (c) and side (d) \mbox{\ce{CsBr}} layers shown in isolation. The snapshots were constructed from averaged reference positions. The relative positions of the Cs and Br ions in these layers highlight the structural distinction between the two facet types.

To investigate the surface free energies of different facets, two slab models were constructed. 
Representative slabs exposing the top and side facets are shown in panels (e) and (f) of figure~\mbox{\ref{fig:top-side-facets}}, respectively. The main calculations used the slabs containing three \ce{PbBr2} layers and four \mbox{\ce{CsBr}} layers along the surface normal. Additional consistency calculations used thicker slabs containing five \mbox{\ce{PbBr2}} layers and six \mbox{\ce{CsBr}} layers, as described in appendix~\mbox{\ref{app:five_layer_slabs}}.
Each slab contained two identical terminating surfaces in order to avoid artificial asymmetry and to allow the total surface contribution to be written as the sum of two equivalent terms. For each facet class, three slab sizes were analyzed. The systems contained a total of $N=1088$, $2448$, and $4352$ atoms, corresponding to $N_{\mathrm{Pb}}=192$, $432$, and $768$ lead atoms, respectively, equivalent to the number of stoichiometric \ce{CsPbBr3} formula units. The corresponding areas of a single surface were $A=21.995$, $49.489$, and $87.980$~nm$^2$ for the top facet and $A=22.013$, $49.530$, and $88.053$~nm$^2$ for the side facet. Along the direction normal to the surface, a vacuum gap of $\geqslant 4~\mathrm{nm}$ was introduced to suppress interactions between periodic images.

The initial slab geometries were obtained by cleaving the relaxed bulk crystal along the selected directions. To represent the \ce{CsBr}-enriched surface structure indicated by previous atomistic and experimental studies, an additional \ce{CsBr} layer relative to the stoichiometric \ce{CsPbBr3} composition was included in the slab models \cite{Stelmakh2021Ligand,Chen2020NMR,Yang2021PCCP,Stelmakh2024Faceting}. The resulting slabs were then relaxed at the same temperature as the bulk system and preserved their crystalline structure during the subsequent simulations. Since the additional layer renders the slabs nonstoichiometric, the surface free energy cannot be obtained directly from the conventional stoichiometric expression. The required thermodynamic treatment is presented in section~\ref{sec:nonstoich}.

\section{Methodology for absolute free-energy calculations}
\label{sec:free_energy}

The absolute Helmholtz free energies of the bulk and slab \ce{CsPbBr3} systems were calculated using the Frenkel--Ladd method \cite{FrenkelLadd1984}, also known as the Einstein crystal method. The basic idea of this approach is not to determine the absolute free energy of a solid directly, but rather to obtain it by thermodynamic integration between the real crystalline system and a reference harmonic crystal whose free energy is known analytically. In this reference state, referred to as the Einstein crystal, each particle is harmonically tethered to its equilibrium position in the crystal lattice.

Several practical implementations and modifications of the Frenkel--Ladd approach exist. One of them is the Einstein molecule method, in which one selected particle or molecule, rather than the centre of mass of the entire system, is fixed in order to remove the translational zero mode \cite{VegaNoya2007}. Practical procedures for applying the Einstein crystal/Einstein molecule methodology to atomic solids in the GROMACS and LAMMPS packages were described by Aragones, Valeriani, and Vega \cite{Aragones2012}. A further generalization of this idea to molecular crystals in GROMACS was presented in reference~\cite{Aragones2013}. A related approach, formulated within the Einstein molecule framework with identical force constants, was also extended to nonperiodic and semiperiodic systems by Pretti and Mittal \cite{Pretti2019}.

In the present calculations, we used a mixed potential that directly interpolates between the Einstein crystal and the real interacting system:
\begin{equation}
U_{\lambda} = \lambda U_{\mathrm{real}} + (1-\lambda)U_{\mathrm{Ein}},
\qquad
0 \leqslant \lambda \leqslant 1.
\label{eq:coupled_potential}
\end{equation}
In this formulation, \(\lambda=0\) corresponds to the reference Einstein crystal, whereas \(\lambda=1\) corresponds to the real crystal described by the selected force field.

In this work, we did not use the standard variant with the same harmonic tethering for all atoms. Instead, we employed the Einstein crystal formalism with a fixed centre of mass and different force constants for different atomic species, as proposed by Khanna et al. \cite{Khanna2021}. This is a natural choice for the multicomponent ionic crystal \ce{CsPbBr3}, since Cs, Pb, and Br atoms have different masses, different local environments, and different characteristic amplitudes of thermal motion. Fixing the centre of mass is an essential step in Frenkel--Ladd-type methods, because without such a constraint the crystal can freely translate as a whole, which leads to a singularity as the reference harmonic state is approached. Thus, thermodynamic integration is performed not between an unconstrained real crystal and an unconstrained Einstein crystal, but between a real crystal with a fixed centre of mass and an Einstein crystal with a fixed centre of mass.

The free energy of the real system with a fixed centre of mass can therefore be written as
\begin{equation}
F_{\mathrm{real}}^{\mathrm{CM}}
=
F_{\mathrm{Ein}}^{\mathrm{CM}}
+
\int_0^1
\left\langle
\frac{\partial U_{\lambda}}{\partial \lambda}
\right\rangle_{\lambda}
\, \rd\lambda .
\label{eq:free_energy_decomposition}
\end{equation}
Here, \(F_{\mathrm{Ein}}^{\mathrm{CM}}\) is the analytical free energy of the Einstein crystal with a fixed centre of mass, evaluated for the set of force constants \(\{\alpha_{\mathrm{Cs}}, \alpha_{\mathrm{Pb}}, \alpha_{\mathrm{Br}}\}\) according to the formalism of Khanna et al.~\cite{Khanna2021}. From equation~\eqref{eq:coupled_potential}, the derivative of the mixed potential with respect to the coupling parameter is
\begin{equation}
\left\langle
\frac{\partial U_{\lambda}}{\partial \lambda}
\right\rangle_{\lambda}
=
\left\langle
U_{\mathrm{real}} - U_{\mathrm{Ein}}
\right\rangle_{\lambda},
\label{eq:dUdlambda_mixed}
\end{equation}
{Here $\langle\cdots\rangle_\lambda$ denotes an average over configurations sampled using the mixed potential $U_\lambda$, with the centre of mass fixed. Both component energies are evaluated for the same configurations.}

The full free energy of the system, including the corresponding corrections, can be written as
\begin{equation}
F_{\mathrm{real}}
=
F_{\mathrm{Ein}} +
\big(F_{\mathrm{Ein}}^{\mathrm{CM}} - F_{\mathrm{Ein}}\big) +
\big(F_{\mathrm{real}}^{\mathrm{CM}} - F_{\mathrm{Ein}}^{\mathrm{CM}}\big) +
\big(F_{\mathrm{real}} - F_{\mathrm{real}}^{\mathrm{CM}}\big).
\label{eq:total_free_energy}
\end{equation}
In practice, the first, second, and fourth terms can be evaluated analytically; the corresponding expressions for the case of different force constants are given in reference~\cite{Khanna2021}. The third term in equation~\eqref{eq:total_free_energy}, as follows from equation~\eqref{eq:free_energy_decomposition}, is obtained by thermodynamic integration.

The integral in equation~\eqref{eq:free_energy_decomposition} was evaluated numerically using a set of MD simulations at different values of \(\lambda\), in each of which the quantity \(U_{\mathrm{real}}-U_{\mathrm{Ein}}\) was averaged. The numerical evaluation of the thermodynamic integral is described in
Appendix~\ref{app:thermodynamic_integral}. The Einstein potential was defined as
\begin{equation}
U_{\mathrm{Ein}}
=
\sum_i
\alpha_{\xi(i)}
\left|
\mathbf{r}_i-\mathbf{r}_i^0
\right|^2,
\label{eq:einstein_potential}
\end{equation}
where \(\mathbf{r}_i\) is the instantaneous position of atom \(i\), \(\mathbf{r}_i^0\) is its reference position in the averaged crystal structure, and \(\alpha_{\mathrm{Cs}}\), \(\alpha_{\mathrm{Pb}}\), and \(\alpha_{\mathrm{Br}}\) are the harmonic tethering force constants for the corresponding atomic species.

The force constants \(\alpha_{\mathrm{Cs}}\), \(\alpha_{\mathrm{Pb}}\), and \(\alpha_{\mathrm{Br}}\) were determined from preliminary equilibrium MD simulations. For each atomic species, the mean-square displacement of atoms from their average positions was calculated, after which the harmonic tethering constant was estimated using the relation given in the section on free energies of solids in the monograph by Frenkel and Smit \cite{FrenkelSmit}. For a harmonic potential written in the form \(\alpha |\mathbf{r}-\mathbf{r}_0|^2\), this relation can be expressed as
\begin{equation}
\alpha_{\xi}
=
\frac{3}
{2 \beta
\left\langle
\left|
\mathbf{r} - \mathbf{r}_0
\right|^2
\right\rangle_{\xi}},
\qquad
\beta = \frac{1}{k_{\mathrm{B}}T},
\label{eq:spring_from_msd}
\end{equation}
where \(\xi \in \{\mathrm{Cs}, \mathrm{Pb}, \mathrm{Br}\}\). If the harmonic potential is instead written in the alternative form \(\frac{1}{2}k|\mathbf{r}-\mathbf{r}_0|^2\), the corresponding force constant is \(k_{\xi}=3k_{\mathrm{B}}T/\langle|\mathbf{r}-\mathbf{r}_0|^2\rangle_{\xi}\). This choice of force constants matches the amplitudes of thermal fluctuations in the real crystal to those in the reference harmonic field and improves the numerical efficiency of the integration.

Thus, in this work, the general idea of the Frenkel--Ladd method was used as the basis for the calculation of the absolute Helmholtz free energy, whereas the specific formalism, analytical corrections for the fixed centre of mass, and different force constants for Cs, Pb, and Br atoms were taken from the approach of Khanna et al. \cite{Khanna2021}. The resulting absolute free energies of the bulk and slab systems were subsequently used to evaluate the surface free energies of the corresponding facets.

\section{Surface free energy of nonstoichiometric slabs}
\label{sec:nonstoich}

For a slab with two identical free surfaces of area $A$, whose stoichiometry matches that of the bulk crystal, the surface free energy $\gamma$ is usually defined from
\begin{equation}
F_{\mathrm{slab}}=F_{\mathrm{bulk}}+2\gamma A,
\label{eq:stoich}
\end{equation}
where $F_{\mathrm{slab}}$ is the free energy of the slab and $F_{\mathrm{bulk}}$ is the Helmholtz free energy of the bulk crystal for an equivalent amount of material in the thermodynamic limit. In the present case, however, the relaxed top and side slabs require an additional \ce{CsBr} layer in order to remain structurally stable. As a result, the slab stoichiometry differs from that of bulk \ce{CsPbBr3}, and equation~\eqref{eq:stoich} cannot be applied directly.

To account explicitly for the nonstoichiometric surface excess, 
the bulk contribution of the free energy was singled out from the total sum.
 As a result, the free energy of a slab of type $i$ ($i=\mathrm{top},\mathrm{side}$) was therefore written as
\begin{equation}
F_{\mathrm{slab}}^{(i)}
= N_{\mathrm{Pb}}^{(i)}f_{\ce{CsPbBr3}}
+ \Delta N_{\ce{CsBr}}^{(i)}f_{\ce{CsBr}}
+ 2\gamma_i A_i,
\label{eq:nonstoich_main}
\end{equation}
where $N_{\mathrm{Pb}}^{(i)}$ is the number of Pb atoms in the slab and, equivalently, the number of stoichiometric \ce{CsPbBr3} formula units included in the bulk reference. The quantity $f_{\ce{CsPbBr3}}$ is the bulk Helmholtz free energy per \ce{CsPbBr3} formula unit, $\Delta N_{\ce{CsBr}}^{(i)}$ is the number of excess \ce{CsBr} units relative to the stoichiometric slab composition, $A_i$ is the area of one free surface, 
and $f_{\rm CsBr}=f_c=f_{\rm Cs}+f_{\rm Br}$ is  the Helmholtz free energy per \ce{CsBr} unit given  by a species-resolved reference contribution constructed from the bulk \ce{CsPbBr3} crystal.

For comparison between slabs of different lateral sizes, equation~\eqref{eq:nonstoich_main} was divided by the surface area and all size-dependent quantities were extrapolated independently. The surface free energy in the thermodynamic limit was therefore evaluated as
\begin{equation}
\gamma_i^{\infty}(f_c)=\frac{1}{2}\left[\left(\frac{F_{\mathrm{slab}}^{(i)}}{A_i}\right)_{\infty}-\left(\frac{N_{\mathrm{Pb}}^{(i)}}{A_i}\right)_{\infty} f_{\ce{CsPbBr3}}-\left(\frac{\Delta N_{\mathrm{CsBr}}^{(i)}}{A_i}\right)_{\infty} f_c\right].
\label{eq:gamma_thermodynamic_limit}
\end{equation}
Thus, the extraction of $\gamma$ does not rely on a finite-size value of any individual slab quantity. Instead, the slab free-energy per surface area, the number of Pb per surface area, and the excess-\ce{CsBr} per surface area are all taken in the thermodynamic limit.

A separate calculation of the free-energy contribution from the additional \ce{CsBr} layer was not performed, because this would require decomposing the total entropy of the interacting crystal into individual atomic contributions, which is not uniquely defined within the present free-energy framework. Instead, we estimate lower and upper bounds for the possible values of $f_c$ based on the energetic part of the single-ion contributions. Specifically, for each atom of type $\alpha$, the corresponding free-energy contribution can be represented as
\begin{equation}
f_{\alpha}=U_{\alpha}-TS_{\alpha},
\label{eq:fa}
\end{equation}
where $U_{\alpha}$ is the interaction energy of the atom with its environment, evaluated directly from the force field as described in appendix~\ref{app:Uion_calculation}, and $S_{\alpha}$ is the corresponding entropic contribution. Since $S_{\alpha}\geqslant 0$ and $T\geqslant 0$, the interaction energies $U_{\alpha}$ define an upper bound for the ionic free-energy contributions, leading to
\begin{equation}
f_c\leqslant U_{\mathrm{Cs}}+U_{\mathrm{Br}}.
\label{eq:upper_mu}
\end{equation}
To obtain the lower bound, we start from the free-energy balance for one bulk \ce{CsPbBr3} formula unit,
\begin{equation}
f_{\ce{CsPbBr3}}=f_{\mathrm{Cs}}+f_{\mathrm{Pb}}+3f_{\mathrm{Br}},
\label{eq:bulk_balance}
\end{equation}
which can be rearranged as
\begin{equation}
f_c=f_{\ce{CsPbBr3}}-\left(f_{\mathrm{Pb}}+2f_{\mathrm{Br}}\right).
\label{eq:rearranged}
\end{equation}
It follows from this expression that $f_c$ attains its minimum value when $f_{\mathrm{Pb}}+2f_{\mathrm{Br}}$ is maximized. Applying the same entropy-based upper-bound argument to $f_{\mathrm{Pb}}+2f_{\mathrm{Br}}$ gives the corresponding lower bound for $f_c$:
\begin{equation}
f_c\geqslant f_{\ce{CsPbBr3}} - (U_{\mathrm{Pb}}+2U_{\mathrm{Br}}).
\label{eq:lower_mu}
\end{equation}

The anisotropy relevant to the growth problem was characterized by the difference between the surface free energies of the top and side facets, $\gamma_{\mathrm{side}}-\gamma_{\mathrm{top}}$, and by the ratio $R=\gamma_{\mathrm{top}}/\gamma_{\mathrm{side}}$. Both quantities were evaluated over the entire admissible range of $f_c$ in order to assess the possible intrinsic thermodynamic preference for one of the two facet classes in \ce{CsPbBr3} nanocrystals.

It should be emphasized that the quantities obtained in this way are intrinsic surface free energies of the bare inorganic nanocrystal model. They are not intended to represent the fully effective surface free energies under realistic synthesis conditions, where ligands, solvent, precursor adsorption, and kinetic effects can substantially modify the relative stability of the facets \cite{Pradhan2022Mystery,DeTrizio2023Surface}.

\section{Results and discussion}
\label{sec:results}

\subsection{Free energy of the bulk crystal}
\label{sec:bulk_results}

The first step was to determine the Helmholtz free energy of the bulk \ce{CsPbBr3} crystal, which is subsequently used as the bulk reference for the slab systems. To this end, the absolute free energy was calculated for several periodic cell sizes, after which the dependence of the free energy per formula unit on the system size was analyzed. Since, in the stoichiometric bulk crystal, the number of formula units is equal to the number of lead atoms, the normalization was performed with respect to $N_{\mathrm{Pb}}$.

\begin{figure}[htbp]
\centering
\includegraphics[width=0.47\textwidth]{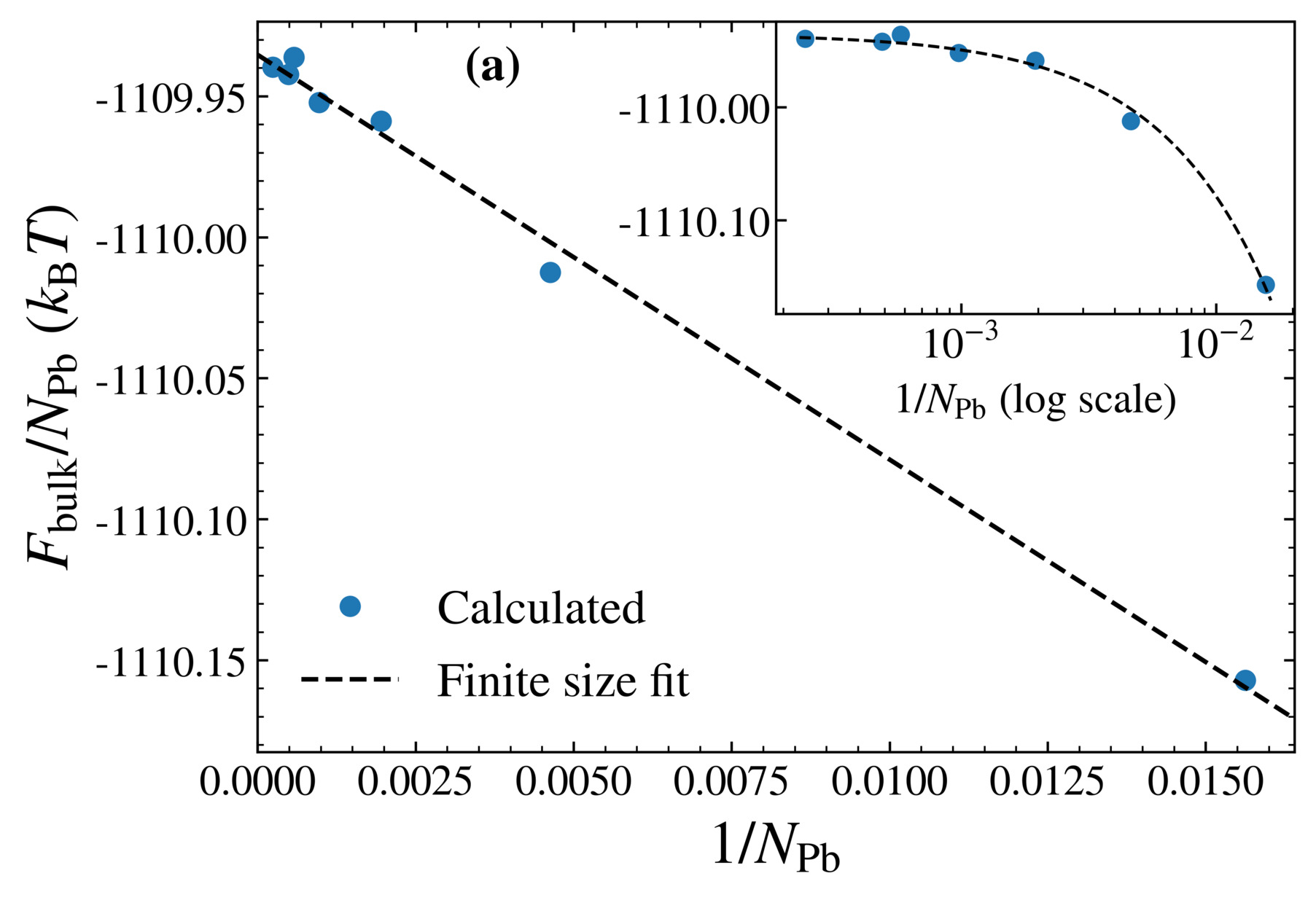}
\hfill
\includegraphics[width=0.47\textwidth]{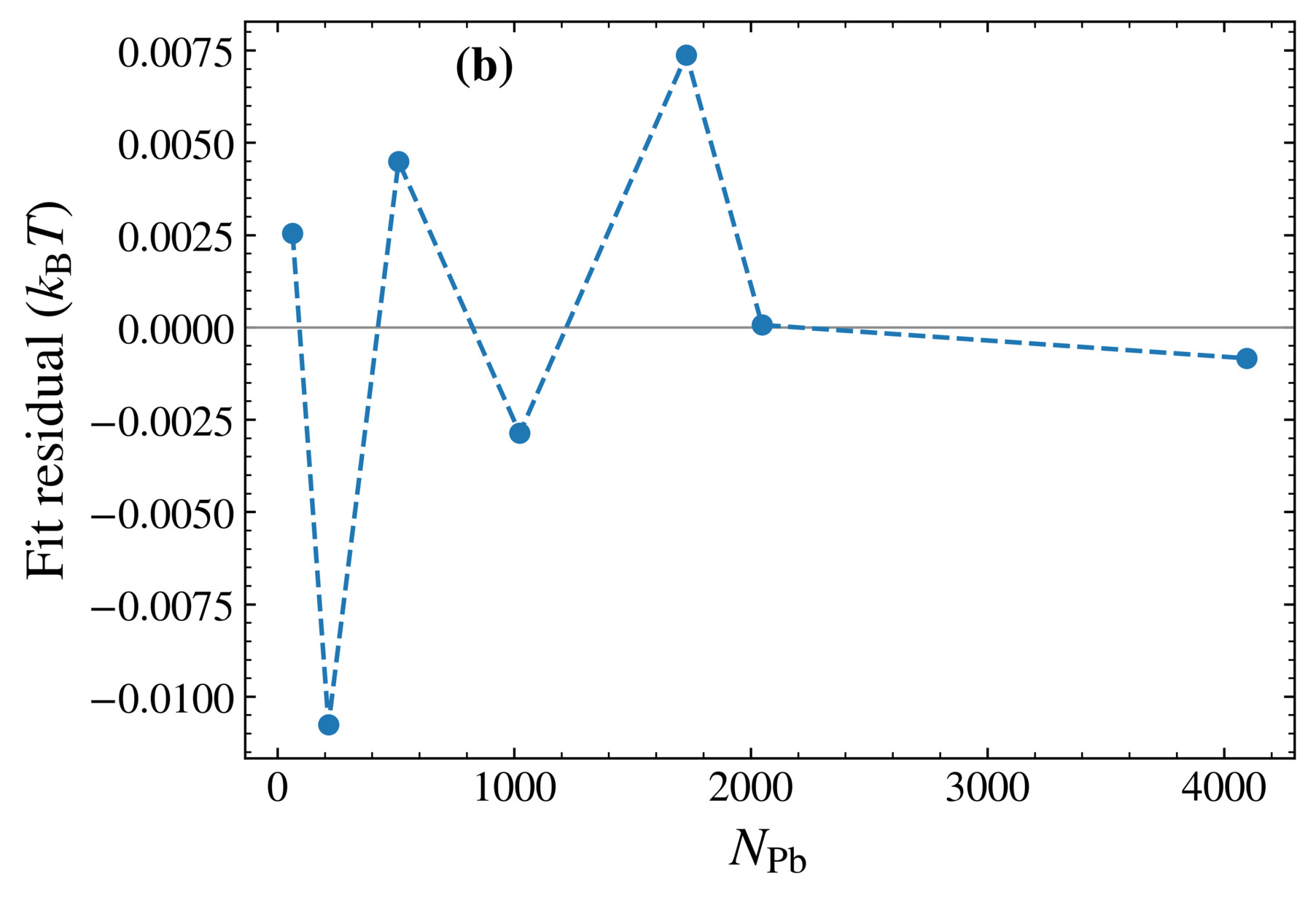}
\caption{(Colour online) Finite-size dependence of the bulk Helmholtz free energy per CsPbBr$_3$ formula unit. (a) Calculated values of $F_{\mathrm{bulk}}/N_{\mathrm{Pb}}$ vs $1/N_{\mathrm{Pb}}$, together with the fit $f_\infty+a/N_{\mathrm{Pb}}$. The inset shows the same data and fit using a logarithmic horizontal axis. (b) Fit residuals expressed in $k_{\mathrm{B}}T$ per formula unit.
}
\label{fig:bulk_free_energy_extrapolation}
\end{figure}

The resulting dependence, shown in figure~\ref{fig:bulk_free_energy_extrapolation}, is well described by the finite-size form
\begin{equation}
\frac{F_{\mathrm{bulk}}(N_{\mathrm{Pb}})}{N_{\mathrm{Pb}}}=f_{\infty}+\frac{a}{N_{\mathrm{Pb}}},
\label{eq:bulk_fit_results}
\end{equation}
where $f_{\infty}$ is the desired free energy of the bulk crystal in the thermodynamic limit. Extrapolation to $N_{\mathrm{Pb}}\rightarrow\infty$ yielded
\begin{equation}
f_{\infty}=-1109.94\, k_{\mathrm{B}}T
\label{eq:f_bulk_value}
\end{equation}
per formula unit. Accordingly, the bulk reference used in the surface-free-energy calculations is $f_{\ce{CsPbBr3}}=f_{\infty}$, with $f_{\infty}$ given by equation~\eqref{eq:f_bulk_value}.

As seen from the right-hand panel of figure~\ref{fig:bulk_free_energy_extrapolation}, the deviations of the individual data points from the extrapolation curve do not show any systematic trend with increasing system size. Their magnitude is approximately $10^{-2}\,k_{\mathrm{B}}T$ per formula unit, i.e., small compared with the absolute value of $f_{\infty}$. This justifies the use of the value in equation~\eqref{eq:f_bulk_value} as a single bulk reference in the subsequent extraction of the surface contribution from the slab free energies. This step is important because the surface free energy is obtained as a difference between large terms; even a small systematic error in $f_{\infty}$ would be transferred directly to $\gamma$.

\subsection{Free energy of slab systems with different facet orientations}
\label{sec:slab_results}

After determining the bulk reference, we calculated the absolute free energies of the slab systems exposing the top and side facets. For each facet orientation, three lateral sizes were considered. The main numerical results are summarized in table~\ref{tab:slab_free_energies}. Here, $N$ denotes the total number of atoms in the slab system, $N_{\mathrm{Pb}}$ is the number of lead atoms, $A$ is the area of one free surface, and $F_{\mathrm{slab}}/A$ is the slab free energy normalized by the surface area.

\begin{table}[htb]
\centering
\caption{Slab free energies per unit surface area for top and side facet orientations.}
\label{tab:slab_free_energies}
\begin{tabular}{lccccc}
\toprule
Facet & $N$ & $N_{\mathrm{Pb}}$ & $\Delta N_{\mathrm{CsBr}}$ & $A$, nm$^2$ & $F_{\mathrm{slab}}/A$, $k_{\mathrm{B}}T/\mathrm{nm}^2$ \\
\midrule
top  & 1088 & 192 & 64  & 21.995 & $-10359.18$ \\
top  & 2448 & 432 & 144 & 49.489 & $-10357.78$ \\
top  & 4352 & 768 & 256 & 87.980 & $-10357.19$ \\
\midrule
side & 1088 & 192 & 64  & 22.013 & $-10350.37$ \\
side & 2448 & 432 & 144 & 49.530 & $-10349.02$ \\
side & 4352 & 768 & 256 & 88.053 & $-10348.40$ \\
\bottomrule
\end{tabular}
\end{table}

\begin{figure}[htb]
\centering
\includegraphics[width=0.47\textwidth]{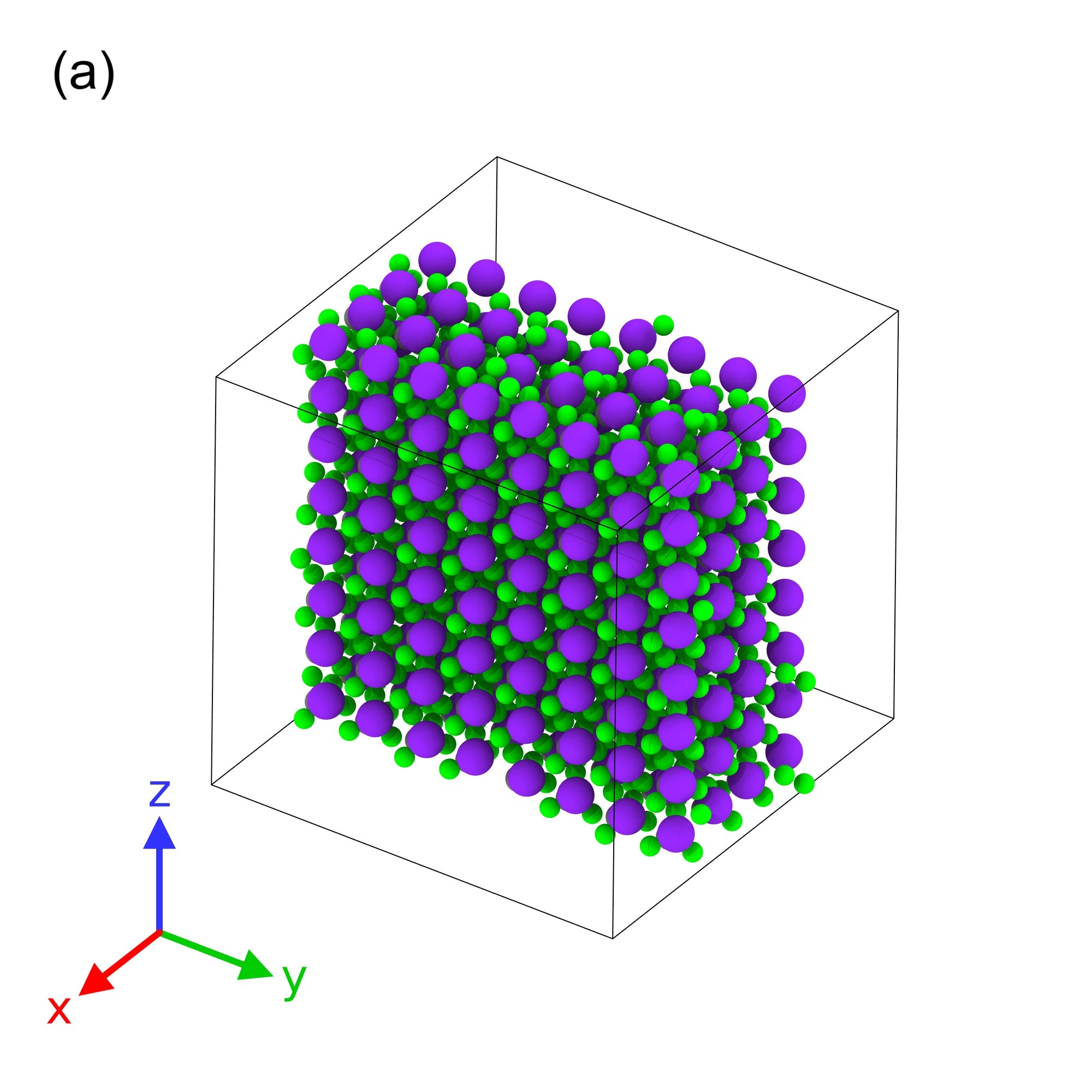}
\includegraphics[width=0.47\textwidth]{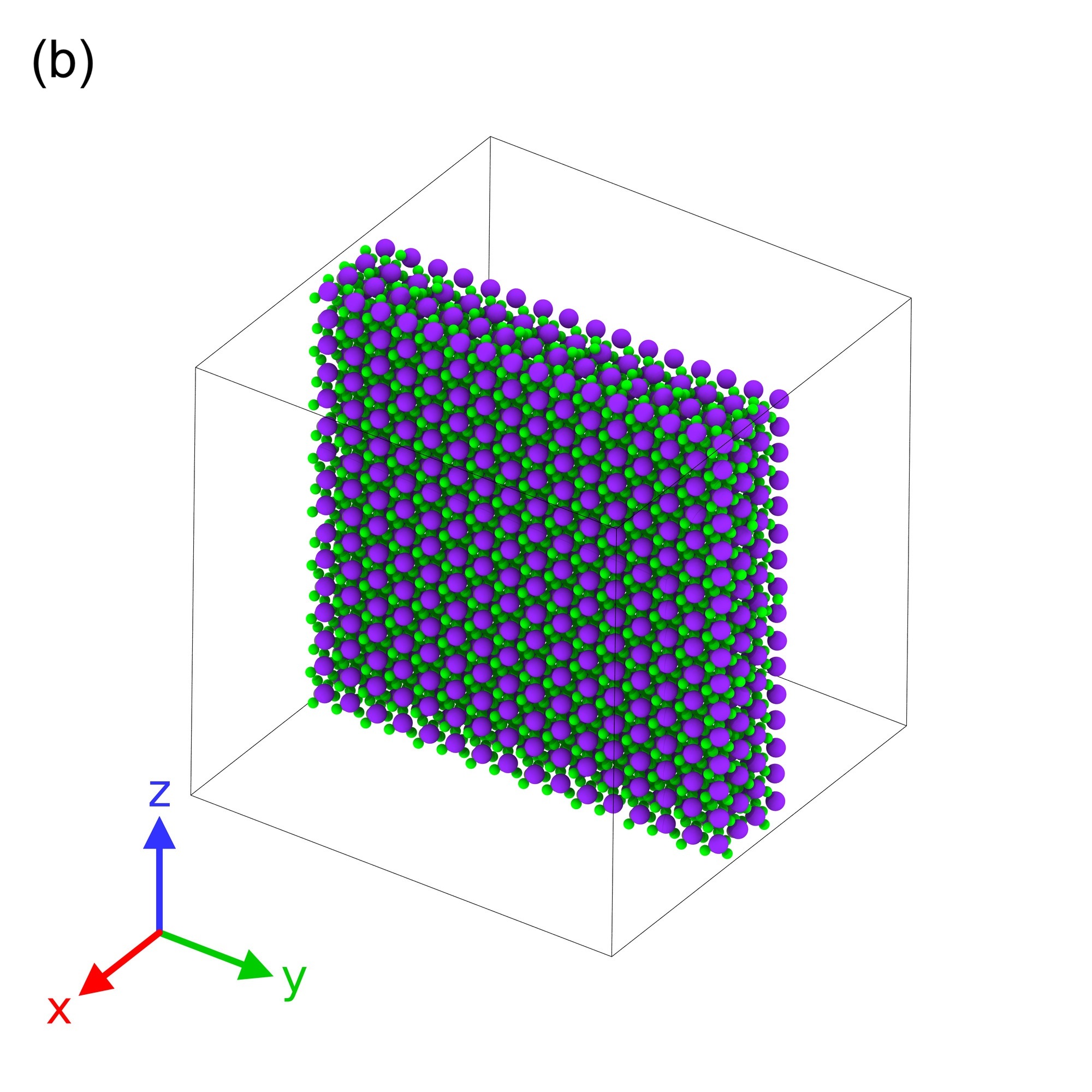}
\caption{(Colour online) Representative snapshots of the slab systems exposing the top facet for the smallest and biggest lateral sizes used in the free-energy calculations.}
\label{fig:slab_snapshots}
\end{figure}

\begin{figure}[h!]
\centering
\includegraphics[width=0.55\textwidth]{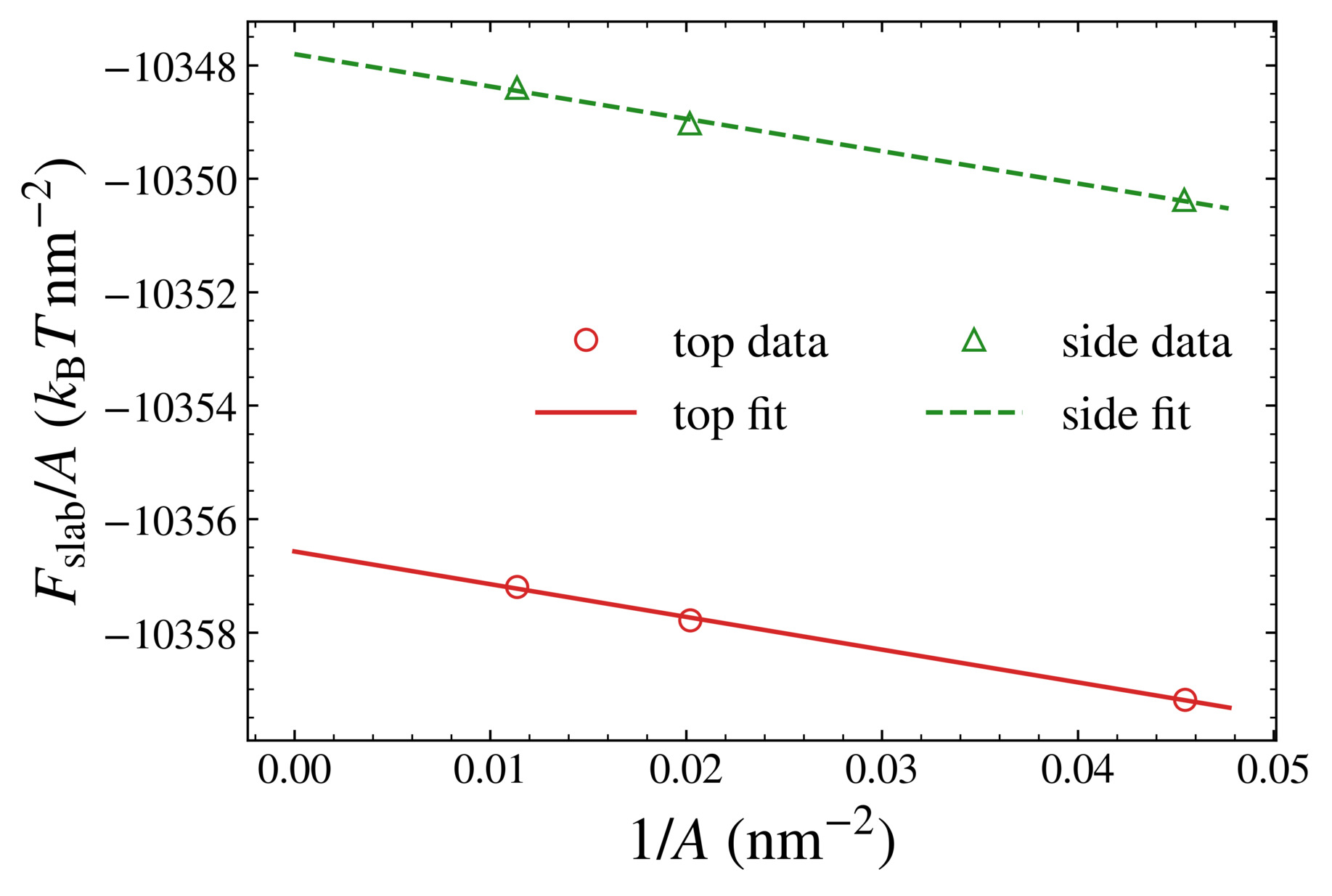}
\caption{(Colour online) Thermodynamic-limit extrapolation of the slab free-energy density $F_{\mathrm{slab}}/A$ for the top and side facets. The fit is performed as a function of the inverse surface area, $1/A$.}
\label{fig:slab_free_energy_extrapolation}
\end{figure}

The slab free-energy density was extrapolated directly as a function of the inverse surface area. The fit shown in figure~\ref{fig:slab_free_energy_extrapolation} used the form
\begin{equation}
\frac{F_{\mathrm{slab}}(A)}{A}=a+\frac{b}{A}.
\label{eq:slab_area_fit}
\end{equation}
This gives the thermodynamic-limit values
\begin{equation}
\left(\frac{F_{\mathrm{slab}}^{\mathrm{top}}}{A}\right)_{\infty}=-10356.57\,k_{\mathrm{B}}T/\mathrm{nm}^2,\qquad \left(\frac{F_{\mathrm{slab}}^{\mathrm{side}}}{A}\right)_{\infty}=-10347.80\,k_{\mathrm{B}}T/\mathrm{nm}^2.
\label{eq:slab_area_limits}
\end{equation}
As a robustness check, we also used a fit containing an additional logarithmic finite-size correction, $a+b/A+c\ln(A)/A$. The corresponding values, $-10356.21$ and $-10347.23\,k_{\mathrm{B}}T/\mathrm{nm}^2$ for the top and side slabs, respectively, are very close to those obtained from equation~\eqref{eq:slab_area_fit}. Therefore, the simpler extrapolation was used in the following surface-free-energy analysis.

\begin{figure}[htb]
\centering

\begin{minipage}[t]{0.48\textwidth}
\vspace{0pt}
\centering
\includegraphics[width=\linewidth]{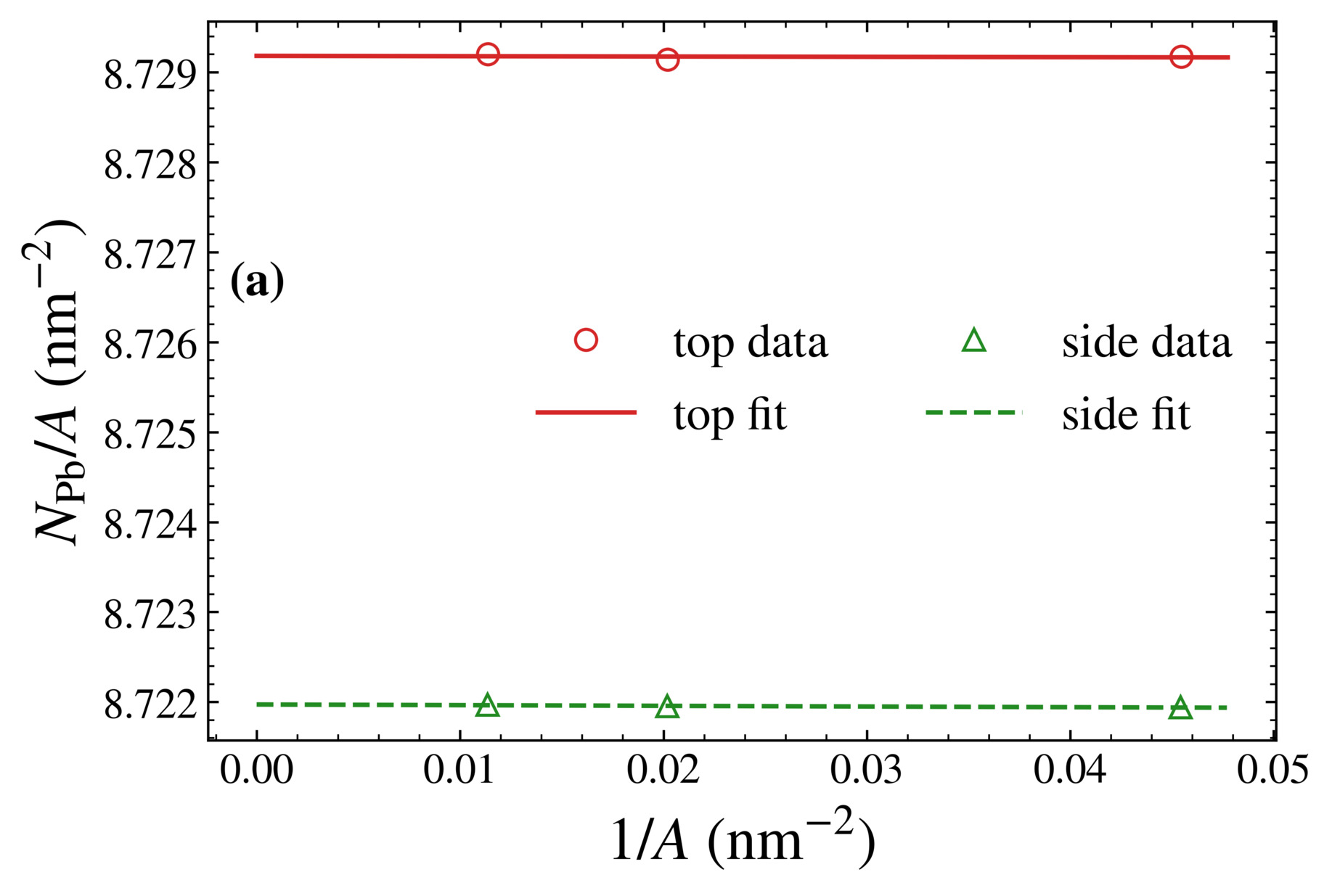}
\end{minipage}
\hfill
\begin{minipage}[t]{0.48\textwidth}
\vspace{0pt}
\centering
\includegraphics[width=\linewidth]{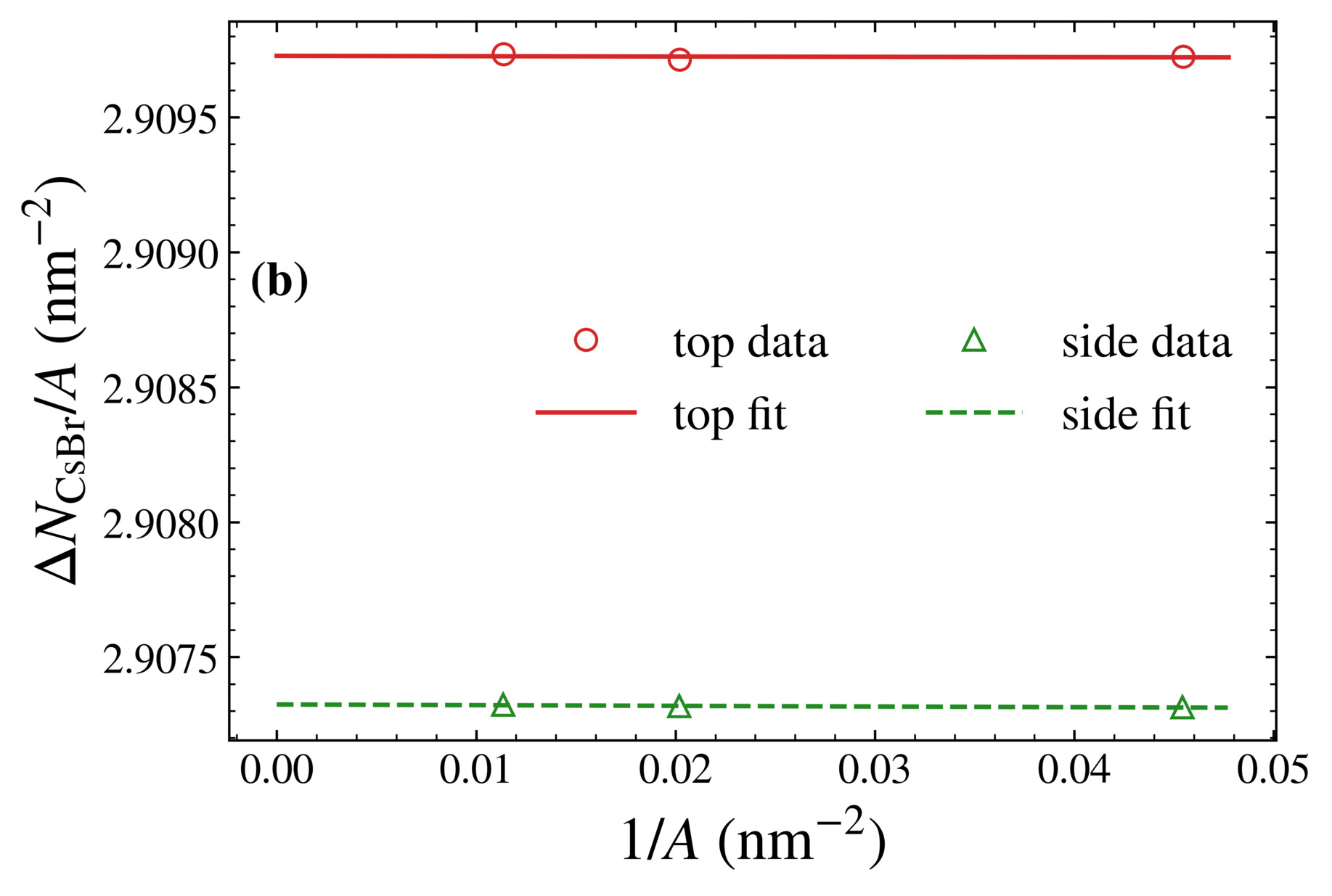}
\end{minipage}

\caption{(Colour online) Thermodynamic-limit extrapolations of the geometric density factors entering equation~\eqref{eq:gamma_thermodynamic_limit}: (a) $N_{\mathrm{Pb}}/A$ and (b) $\Delta N_{\mathrm{CsBr}}/A$ for the top and side slab systems.}
\label{fig:surface_density_extrapolations}
\end{figure}

In addition to $F_{\mathrm{slab}}/A$, equation~\eqref{eq:gamma_thermodynamic_limit} requires the thermodynamic-limit values of $N_{\mathrm{Pb}}/A$ and $\Delta N_{\mathrm{CsBr}}/A$. These quantities were extrapolated independently, as shown in figure~\ref{fig:surface_density_extrapolations}. The resulting values are $(N_{\mathrm{Pb}}/A)_{\infty}=8.72918$ and $8.72197\,\mathrm{nm}^{-2}$ for the top and side facets, respectively, and $(\Delta N_{\mathrm{CsBr}}/A)_{\infty}=2.90973$ and $2.90732\,\mathrm{nm}^{-2}$ for the corresponding excess \ce{CsBr} densities. These values were used in the final evaluation of the surface free energies.

\begin{figure}[htbp]
\centering
\includegraphics[width=0.48\textwidth]{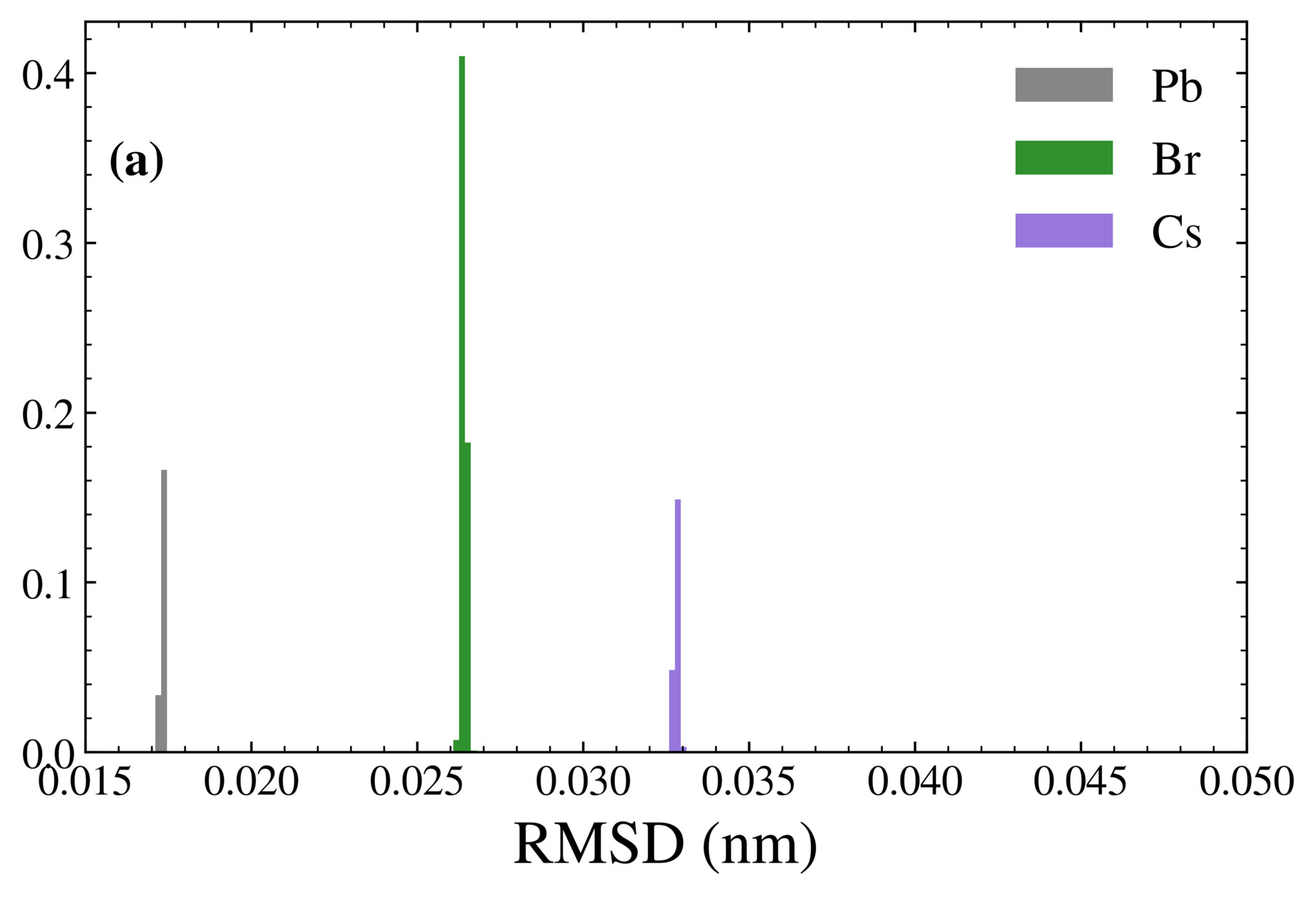}
\hfill
\includegraphics[width=0.48\textwidth]{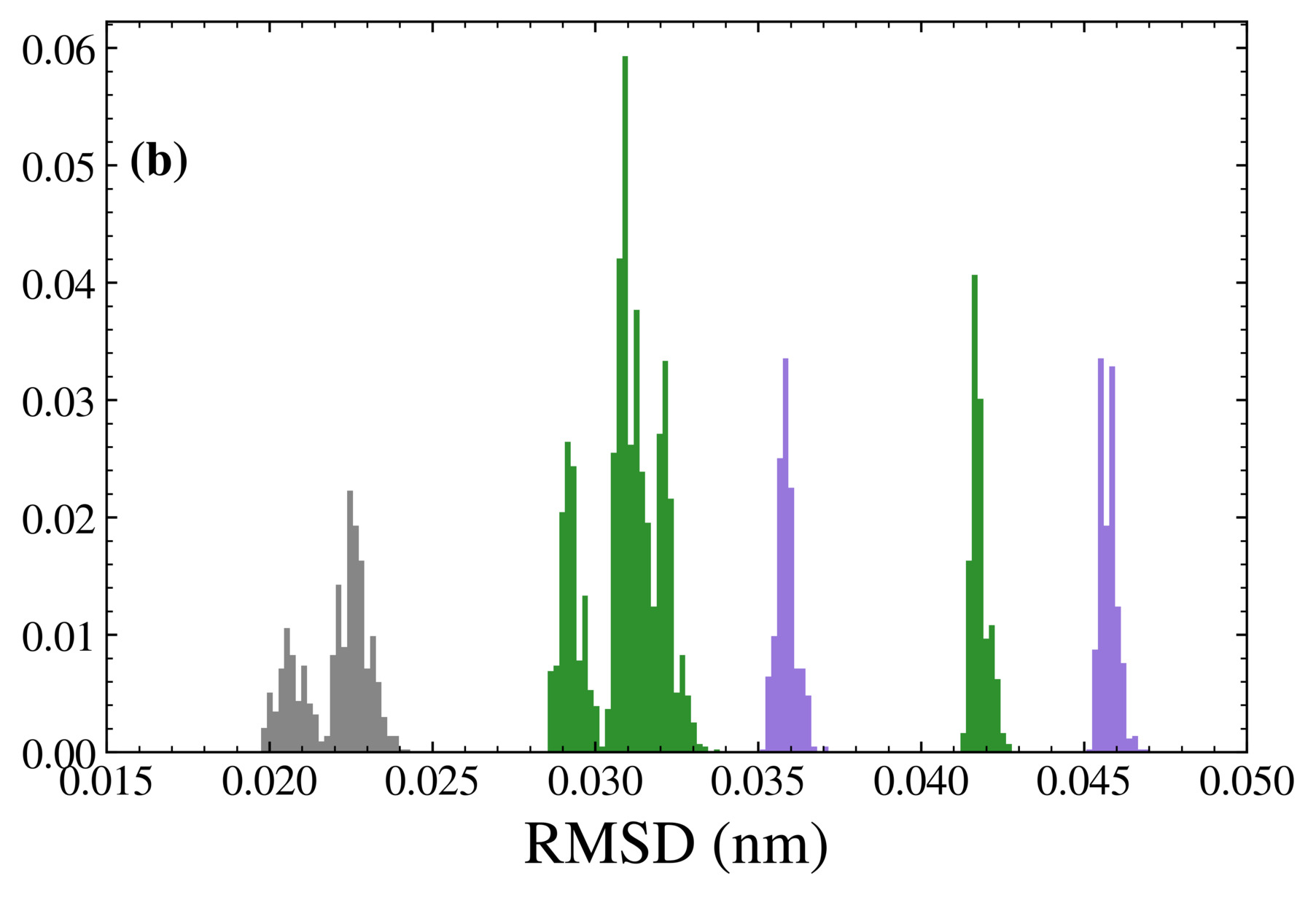}
\hfill
\includegraphics[width=0.48\textwidth]{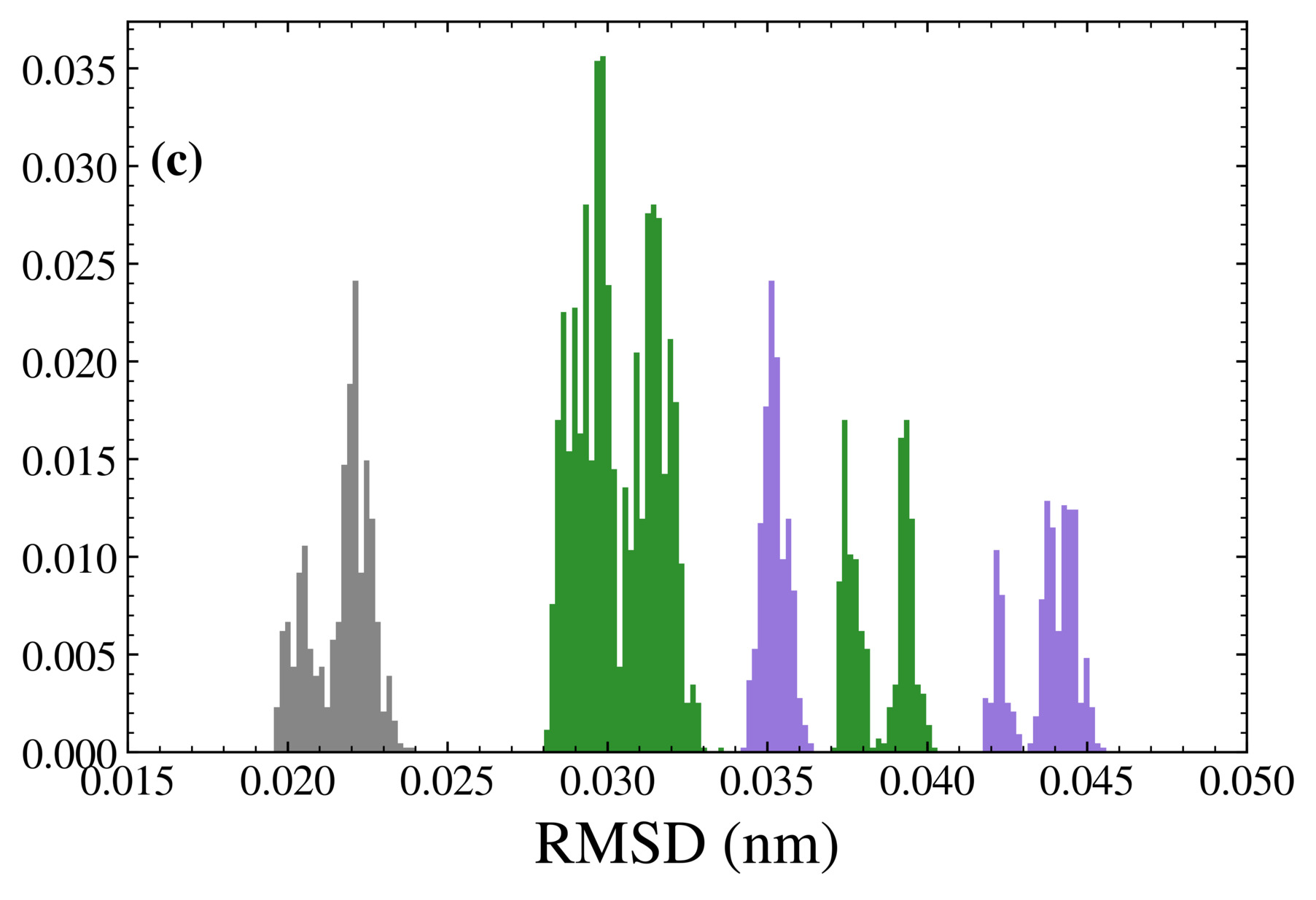}
\caption{(Colour online) Per-atom root-mean-square displacement distributions for \ce{CsPbBr3} systems: bulk crystal (a), slab exposing the top (b) facet, and slab exposing the side (c) facet. Separate distributions are shown for Pb, Br, and Cs atoms. The distributions are normalized by the number of atoms in the corresponding system and are shown for the largest systems considered.}
\label{fig:rmsd_bulk_top_side}
\end{figure}

From a structural point of view, the slab systems preserve crystalline order, but the surfaces noticeably affect the local thermal fluctuations, as demonstrated by the per-atom root-mean-square displacement distributions shown in figure~\ref{fig:rmsd_bulk_top_side}. For the bulk crystal, the RMSD distributions are narrow and well separated for Pb, Br, and Cs atoms, indicating a relatively homogeneous crystalline environment. By contrast, both slab systems exhibit broader and partially split distributions, especially for Cs and Br atoms, which directly participate in the formation of the surface layer. This behaviour is consistent with enhanced surface mobility; the preservation of crystalline order in the slab systems indicates that it does not reflect structural degradation. It also emphasizes that the slab free energies include not only the geometric surface contribution, but also changes in the local atomic dynamics near the surface.

\subsection{Surface free energy and anisotropy of the bare crystal}
\label{sec:bare_anisotropy_results}

\begin{figure}[htbp]
\centering
\includegraphics[width=0.55\textwidth]{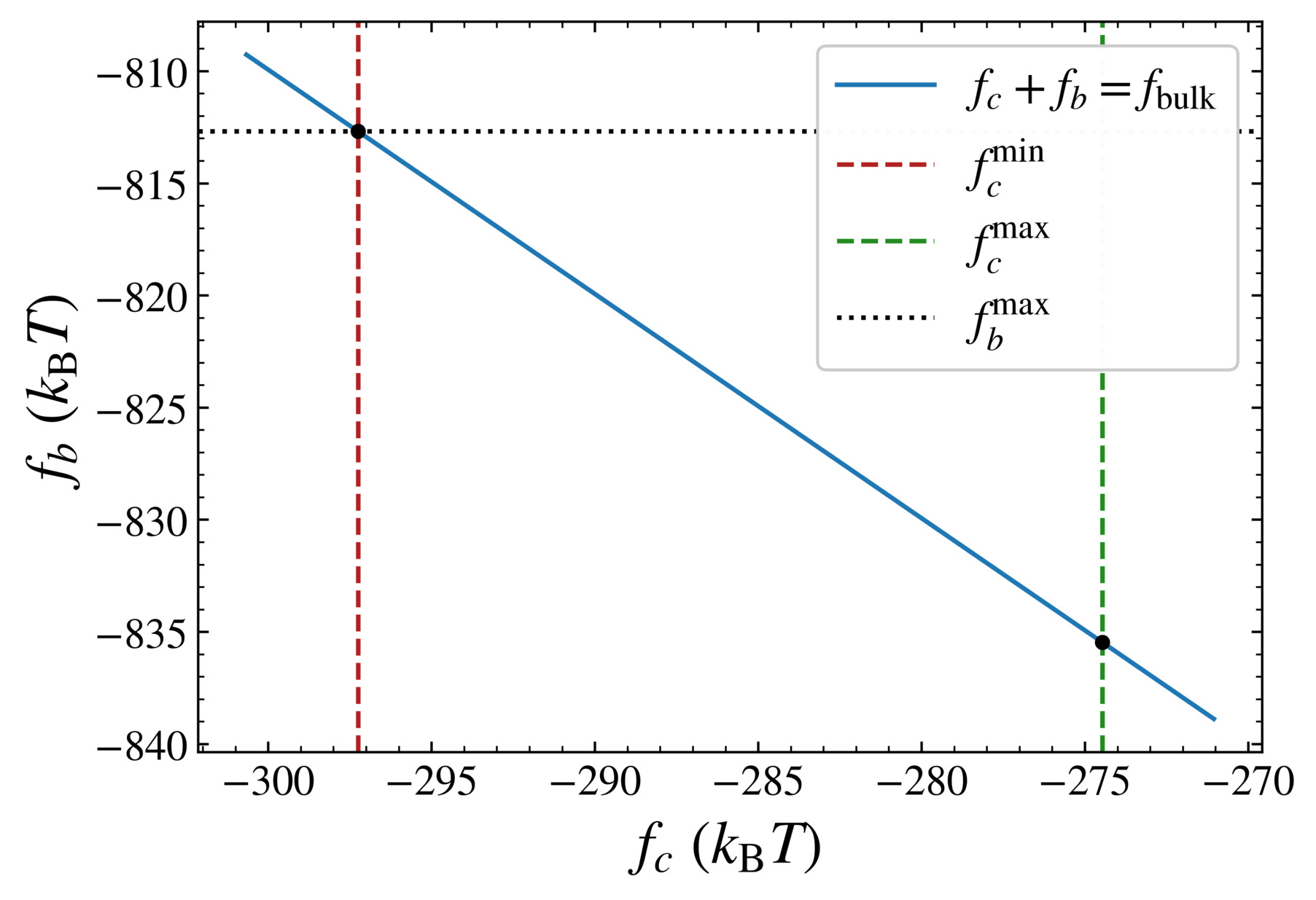}
\caption{(Colour online) Estimate of the admissible interval for $f_c=f_{\mathrm{Cs}}+f_{\mathrm{Br}}$. The upper bound is determined by $U_{\mathrm{Cs}}+U_{\mathrm{Br}}$, whereas the lower bound is obtained from the constraint on $U_{\mathrm{Pb}}+2U_{\mathrm{Br}}$ and the bulk free energy of \ce{CsPbBr3}.}
\label{fig:fc_bounds}
\end{figure}

The admissible interval for the unknown excess-layer contribution \(f_c=f_{\mathrm{Cs}}+f_{\mathrm{Br}}\) was determined from the bounds given in equations~\eqref{eq:upper_mu} and~\eqref{eq:lower_mu}. Using the single-ion interaction energies calculated in appendix~\ref{app:Uion_calculation}, we obtain
\begin{equation}
f_c^{\min}=-297.2468\,k_{\mathrm{B}}T,\qquad f_c^{\max}=-274.4685\,k_{\mathrm{B}}T.
\label{eq:fc_bounds_results}
\end{equation}
Figure~\ref{fig:fc_bounds} schematically illustrates the construction of this interval.

\begin{figure}[htb]
	\centering
	
	\begin{minipage}[t]{0.48\textwidth}
		\vspace{0pt}
		\centering
		\includegraphics[width=\linewidth]{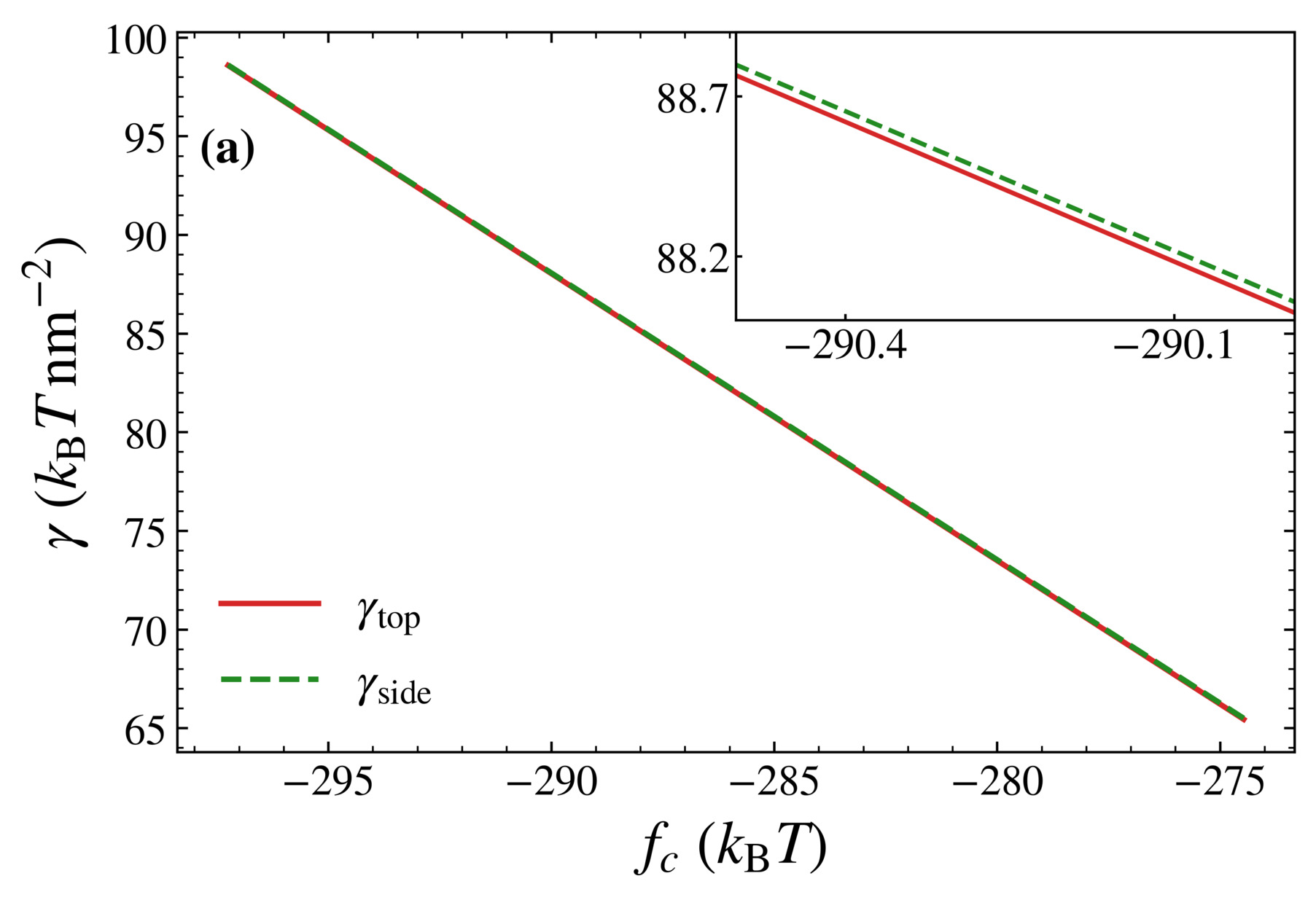}
	\end{minipage}
	\hfill
	\begin{minipage}[t]{0.48\textwidth}
		\vspace{0pt}
		\centering
		\includegraphics[width=\linewidth]{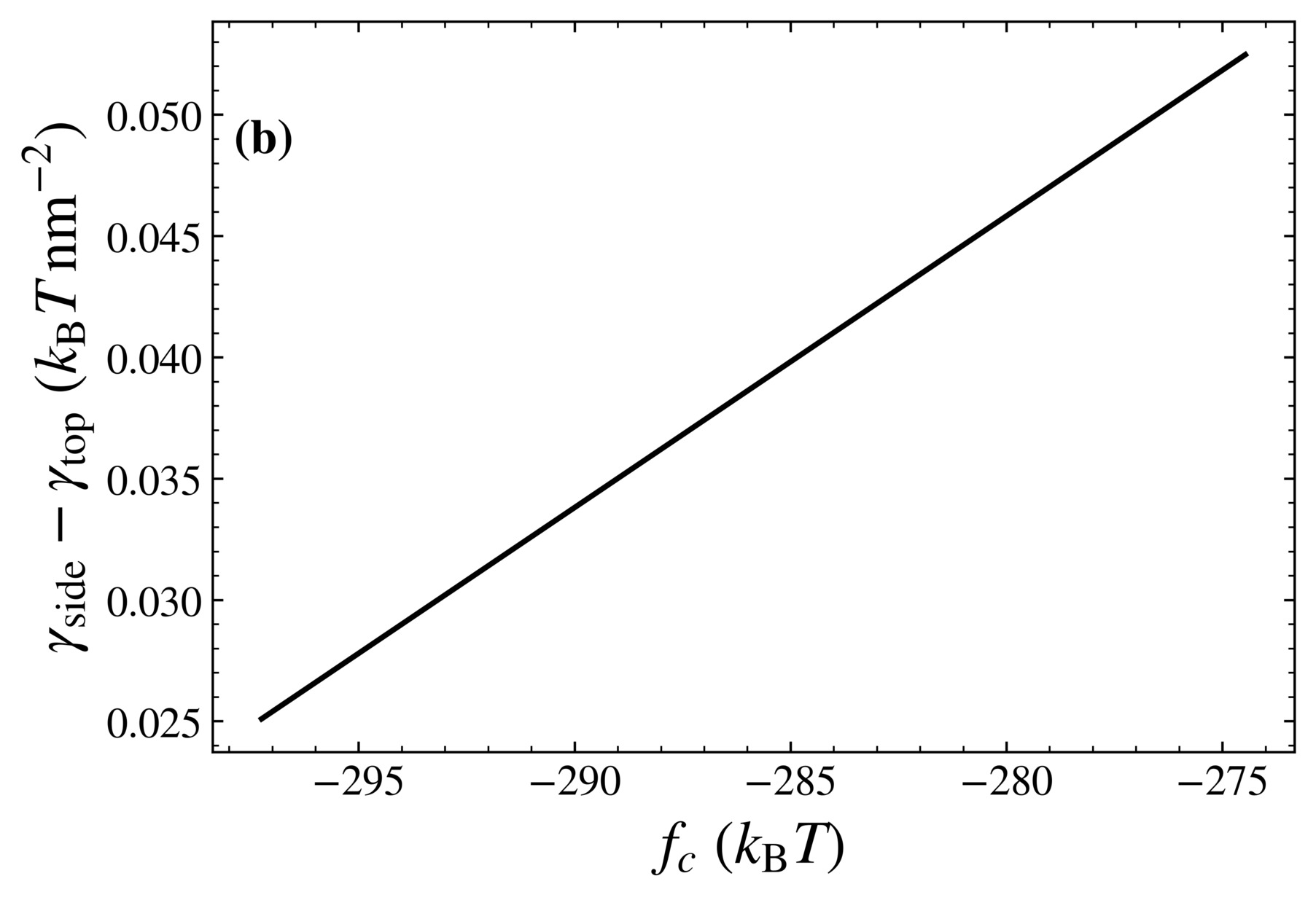}
	\end{minipage}
	\hfill
	\begin{minipage}[t]{0.48\textwidth}
		\vspace{0pt}
		\centering
		\includegraphics[width=\linewidth]{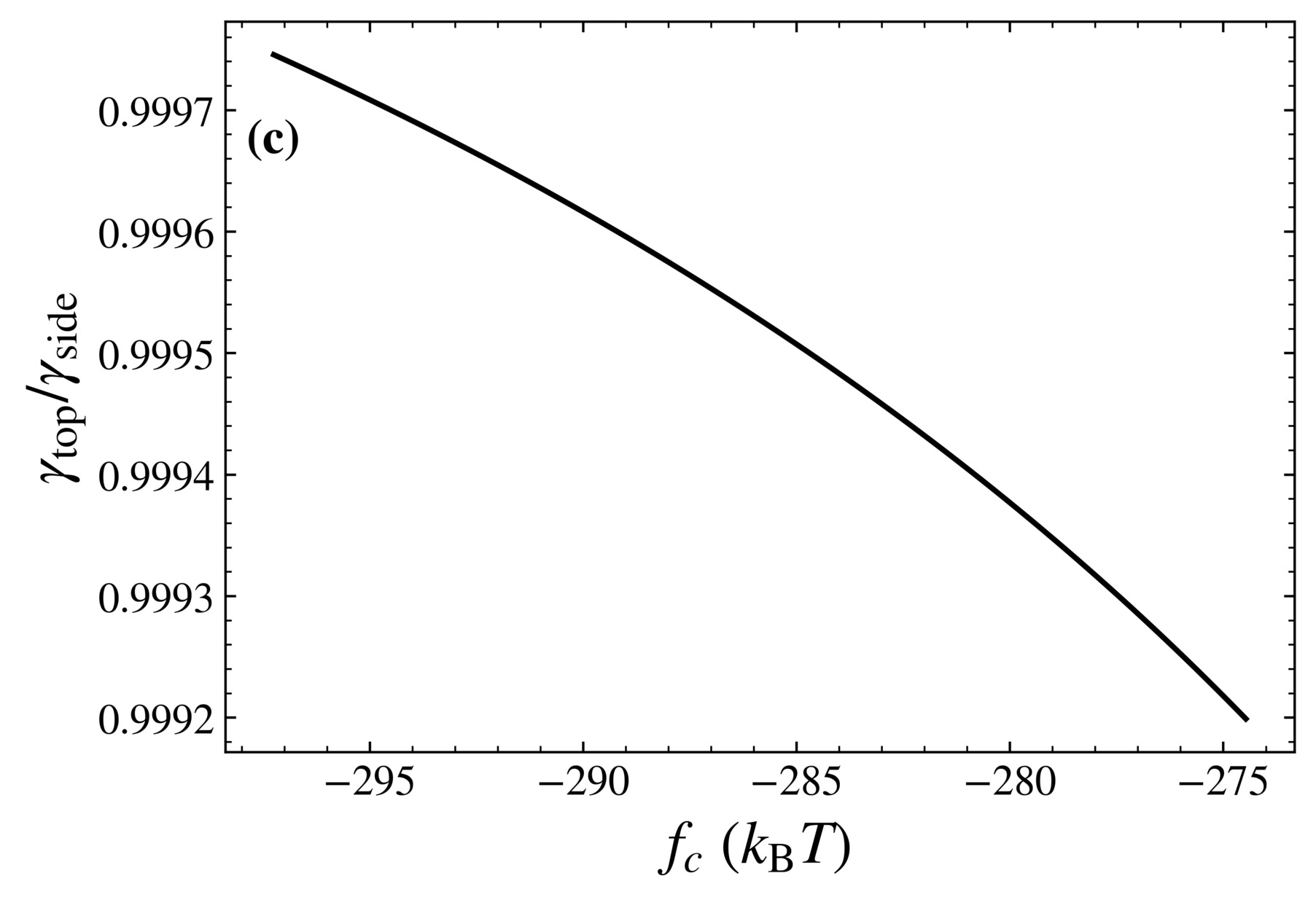}
	\end{minipage}
	
	\caption{(Colour online) Surface-free-energy anisotropy of the bare \ce{CsPbBr3} slabs in the thermodynamic limit.
		(a) Top (red solid line) and side (green dashed line) surface free energies as functions of the unknown excess-layer contribution $f_c$. The inset magnifies a selected interval to resolve the small separation between the curves. (b) Difference $\gamma_{\mathrm{side}}-\gamma_{\mathrm{top}}$.  (c) Ratio $\gamma_{\mathrm{top}}/\gamma_{\mathrm{side}}$.}
	\label{fig:surface_energy_anisotropy}
\end{figure}

The surface free energies were calculated using the thermodynamic-limit expression in equation~\eqref{eq:gamma_thermodynamic_limit} and the extrapolated quantities from section~\ref{sec:slab_results}. Over the entire admissible range of $f_c$, the top and side surface free energies remain very close, as shown in figure~\ref{fig:surface_energy_anisotropy}. The absolute values of $\gamma$ vary substantially with $f_c$, from about $65$ to $99\,k_{\mathrm{B}}T/\mathrm{nm}^2$ (269--410~mN/m), because the free energy of the excess \ce{CsBr} layer is not known exactly. By magnitude they are similar to 
 the surface tension of common metals in vacuum, 500--1900~mN/m~\cite{metals}, which is understandable given the nature of the studied crystal. Importantly, despite experiencing large variations,
the constants change in sync with one another, see figure~\ref{fig:surface_energy_anisotropy}(a), so that the facet anisotropy is much smaller than the absolute uncertainty in $\gamma$.
As  evident from figure~\ref{fig:surface_energy_anisotropy}(b), the difference $\gamma_{\mathrm{side}}-\gamma_{\mathrm{top}}$ remains in the range of $0.025$--$0.052\,k_{\mathrm{B}}T/\mathrm{nm}^2$ throughout the allowed interval of $f_c$. 
\sethlcolor{yellow}{Substituting the corresponding expressions from equation~\eqref{eq:gamma_thermodynamic_limit} shows that this difference
is a linear function of $f_c$, with a slope determined by the difference between the excess CsBr surface densities of the two slabs. Since these densities are nearly identical, varying $f_c$ shifts both surface free energies almost equally. Consequently, the contribution associated with $f_c$ largely cancels in their difference, explaining its much narrower variation compared with the individual surface free energies.} The corresponding surface-free-energy ratio, see figure~\ref{fig:surface_energy_anisotropy}(c), is close to unity,
\begin{equation}
\frac{\gamma_{\mathrm{top}}}{\gamma_{\mathrm{side}}}\in[0.99920,\,0.99975].
\label{eq:gamma_ratio_results}
\end{equation}
Thus, within the considered model, the point estimate of $\gamma_{\mathrm{top}}$ is slightly lower than that of $\gamma_{\mathrm{side}}$, but the difference is very small relative to the absolute magnitudes of the two surface free energies.

This result is directly relevant to the question of possible anisotropic growth of the bare crystal. If the nanocrystal shape were determined only by the equilibrium surface free energies of bare facets, the expected aspect ratio would be close to the ratio of the corresponding surface free energies. Since equation~\eqref{eq:gamma_ratio_results} is close to unity, the equilibrium shape of such a crystal should be close to cubic. In other words, the intrinsic surface thermodynamics of unpassivated \ce{CsPbBr3} does not provide a sufficient driving force for the formation of pronounced nanorods or nanoplatelets.

It is important to emphasize that this conclusion does not imply that surface effects play no role in the formation of \ce{CsPbBr3} morphologies. Rather, it means that the surface free energies of the bare inorganic crystal calculated in this work cannot, by themselves, explain the strong anisotropy observed experimentally. Real anisotropic growth is therefore likely governed by other factors, including selective ligand binding to different facets, facet-dependent ligand coverage, adsorption/desorption kinetics, ligand--ligand interactions, solvent or antisolvent effects, and possible finite-size effects in small nanocrystals. This interpretation is consistent with literature scenarios in which \ce{CsPbBr3} anisotropy is associated with competitive nucleation, ligand-mediated facet blocking, oriented attachment, or pathway-dependent growth \cite{Burlakov2020Competitive,Jeon2020OrientedAttachment,DeTrizio2023Surface,Stelmakh2021Ligand}.

Thus, the calculated absolute free energies of the bulk and slab systems provide a thermodynamic baseline for bare \ce{CsPbBr3}. This baseline shows that the difference between the top and side surface free energies is too small, by itself, to be the primary origin of anisotropic growth. Accordingly, any further explanation of nanorod and nanoplatelet formation must include surface chemistry and kinetic processes, which were deliberately excluded from the present bare-crystal model. The effect of slab thickness on the calculated surface-free-energy anisotropy is discussed in appendix~\ref{app:five_layer_slabs}.

\section*{Acknowledgements}
This work was supported by  
the Swiss National Science Foundation 
(Project  \verb|IZURZ2_224907|, 
Ukrainian-Swiss Joint Research Projects: Call for Proposals 2023 -UA-CH-NANO)
and the National Research Foundation of Ukraine under grant number 2023.05/0019.
The authors  would also like to express their 
deepest gratitude to the men and women of the 
Armed Forces of Ukraine for making this work possible 
through  determination and selfless sacrifice while 
defending the independence and freedom of our country.  


 \appendix
\renewcommand{\thefigure}{A\arabic{figure}}
\setcounter{figure}{0}
\section{Appendix}
\subsection{Numerical evaluation of the thermodynamic integral}
\label{app:thermodynamic_integral}

This appendix provides the numerical details of the thermodynamic integration used in equation~\eqref{eq:free_energy_decomposition}. For the mixed potential defined in equation~\eqref{eq:coupled_potential}, the integrand is
\begin{equation}
g(\lambda)=\left\langle\frac{\partial U_{\lambda}}{\partial \lambda}\right\rangle_{\lambda}=\left\langle U_{\mathrm{real}}-U_{\mathrm{Ein}}\right\rangle_{\lambda}.
\label{eq:app_integrand}
\end{equation}
Thus, for each value of the coupling parameter $\lambda$, an independent MD simulation was performed with the potential $U_{\lambda}$. Along the trajectory, the instantaneous value of $U_{\mathrm{real}}-U_{\mathrm{Ein}}$ was accumulated and averaged over the production part of the trajectory:
\begin{equation}
\bar{g}(\lambda_j)=\frac{1}{M_j}\sum_{t=1}^{M_j}\left[U_{\mathrm{real}}\!\Big(\mathbf{R}_{t}^{(\lambda_j)}\Big)-U_{\mathrm{Ein}}\!\left(\mathbf{R}_{t}^{(\lambda_j)}\right)\right],
\label{eq:app_time_average}
\end{equation}
{where $\mathbf{R}_{t}^{(\lambda_j)}$ denotes the configuration sampled at time step $t$ in the simulation performed at $\lambda=\lambda_j$, and $M_j$ is the number of production configurations used for averaging.}

The thermodynamic integral was evaluated using an $n$-point Gauss--Legendre quadrature on the interval $[0,1]$. Let $x_j$ and $w_j$ be the standard Gauss--Legendre nodes and weights on the interval $[-1,1]$. The corresponding nodes and weights on $[0,1]$ are
\begin{equation}
\lambda_j=\frac{x_j+1}{2},\qquad \widetilde{w}_j=\frac{w_j}{2}.
\label{eq:app_GL_mapping}
\end{equation}
The integral was then approximated as
\begin{equation}
\int_0^1 g(\lambda)\,\rd\lambda\simeq\sum_{j=1}^{n}\widetilde{w}_j\,\bar{g}(\lambda_j).
\label{eq:app_GL_integral}
\end{equation}

In the present calculations, $n=25$ quadrature points were used for each bulk and slab system. Since the Gauss--Legendre nodes lie inside the integration interval, no simulations exactly at $\lambda=0$ or $\lambda=1$ are required. The same set of quadrature nodes and weights was used for all systems, so that differences between the calculated free energies are not affected by changes in the numerical integration scheme.

\begin{figure}[htb]
\centering

\begin{minipage}[t]{0.42\textwidth}
\vspace{0pt}
\centering
\includegraphics[width=\linewidth]{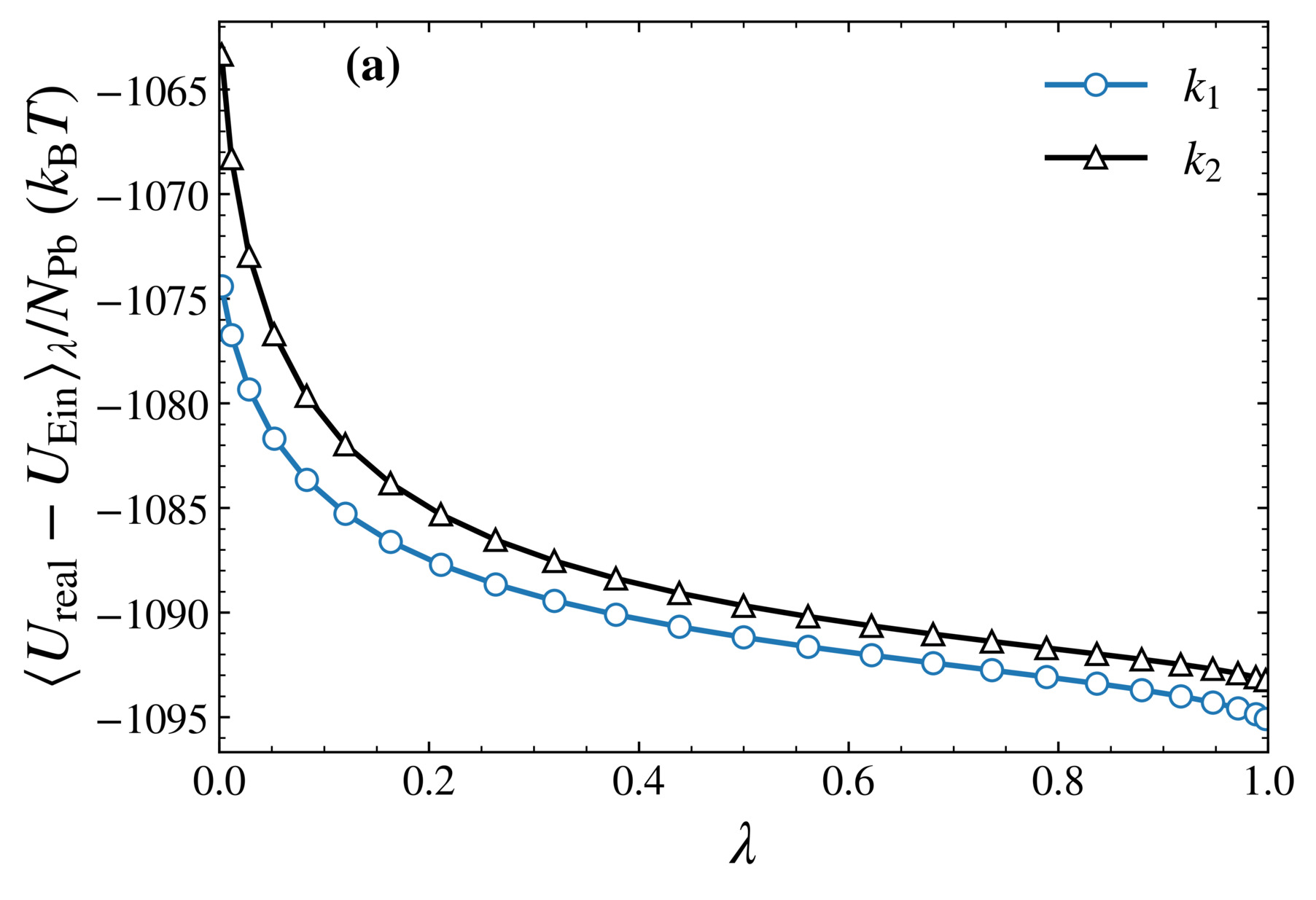}
\end{minipage}
\hfill
\begin{minipage}[t]{0.56\textwidth}
\vspace{0pt}
\centering
\textbf{\scriptsize{(b)}}\\[1.0ex]

\scriptsize
\renewcommand{\arraystretch}{1.25}

\resizebox{\linewidth}{!}{%
\begin{tabular}{lcc}
\toprule
Free-energy term & \(k_1\) & \(k_2\) \\
\midrule
\(\beta f_{\mathrm{Ein}}\)
    & $-19.88270$
    & $-22.04035$ \\

\(\beta(f_{\mathrm{Ein}}^{\mathrm{CM}}-f_{\mathrm{Ein}})\)
    & $-0.008195$
    & $-0.007985$ \\

\(\beta\Delta f_{\mathrm{Ein}\rightarrow\mathrm{real}}^{\mathrm{CM}}\)
    & $-1090.0515$
    & $-1087.8940$ \\

\(\beta(f_{\mathrm{real}}-f_{\mathrm{real}}^{\mathrm{CM}})\)
    & $-0.002140$
    & $-0.002140$ \\

\(\beta f_{\mathrm{real}}\)
    & $-1109.9446235$
    & $-1109.9447385$ \\
\bottomrule
\end{tabular}%
}
\end{minipage}

\caption{(Colour online) Consistency check of the Einstein-crystal free-energy calculation with respect to the choice of harmonic force constants. (a) Thermodynamic-integration curves obtained for two different force-constant sets, \(k_1\) and \(k_2\).
(b) Tabulated free-energy decomposition for the same two calculations (all contributions are normalized per formula unit). Although the individual analytical and thermodynamic-integration terms differ, the final reduced free energies agree within \(1.15\times10^{-4}\,k_{\mathrm{B}}T\) per formula unit.}
\label{fig:app_spring_constant_check}
\end{figure}

As an additional consistency check, the thermodynamic integration was repeated for each bulk and slab system using at least two different sets of harmonic force constants. For the representative example shown in figure~\ref{fig:app_spring_constant_check}, the two sets were $k_1^{\mathrm{Br}}=43.0114$, $k_1^{\mathrm{Pb}}=100.3067$, and $k_1^{\mathrm{Cs}}=27.8885\,k_{\mathrm{B}}T/\mathrm{nm}^2$, and $k_2^{\mathrm{Br}}=32.2586$, $k_2^{\mathrm{Pb}}=75.2300$, and $k_2^{\mathrm{Cs}}=20.916\,k_{\mathrm{B}}T/\mathrm{nm}^2$. Changing the force constants modifies both the analytical Einstein-crystal contribution and the shape of the thermodynamic-integration curve. However, these changes should compensate each other in the final absolute free energy, provided that the integration path is sampled accurately and that the harmonic reference state is sufficiently well matched to the real crystal.

\subsection{Calculation of single-ion interaction energies}
\label{app:Uion_calculation}

This appendix describes the procedure used to estimate the single-ion interaction energies $U_{\mathrm{Cs}}$, $U_{\mathrm{Pb}}$, and $U_{\mathrm{Br}}$, which enter the bounds for the excess-layer free-energy contribution discussed in section~\ref{sec:nonstoich}. A separate calculation of the free-energy contribution from the additional \ce{CsBr} layer was not performed, because this would require decomposing the total entropy of the interacting crystal into individual atomic contributions, which is not uniquely defined within the present free-energy framework. Instead, only the energetic part of the corresponding single-ion contributions was estimated directly from the force field.

For a selected ion $i$ in a given MD configuration, the interaction energy with the surrounding bulk crystal was evaluated as a sum of Lennard-Jones and Coulombic contributions. First, the Lennard-Jones interaction energy of the selected ion with all atoms in the simulation cell was computed using periodic boundary conditions. Second, the direct Coulomb interaction with all atoms inside the central simulation box was evaluated without applying periodic boundary conditions to this Coulomb term. Finally, the long-range Coulomb contribution from periodic copies of the simulation cell was added explicitly, shell by shell.

For a finite number $S$ of periodic-image shells, the cumulative interaction energy was therefore evaluated in the form
\[\mathcal{U}_i(S)=\mathcal{U}_{i}^{\mathrm{LJ}}+\mathcal{U}_{i}^{\mathrm{C},0}+\sum_{s=1}^{S}\mathcal{U}_{i}^{\mathrm{C},s}.\]
Here $\mathcal{U}_{i}^{\mathrm{LJ}}$ is the Lennard-Jones contribution, $\mathcal{U}_{i}^{\mathrm{C},0}$ is the direct Coulomb contribution from the atoms in the central simulation cell, and $\mathcal{U}_{i}^{\mathrm{C},s}$ is the Coulomb contribution from the periodic copies belonging to shell $s$.

The Lennard-Jones part was calculated from the pair potential used in the MD simulations,
\[\mathcal{U}_{i}^{\mathrm{LJ}}=\sum_{j\ne i}4\varepsilon_{ij}\left[\left(\frac{\sigma_{ij}}{r_{ij}^{\mathrm{PBC}}}\right)^{12}-\left(\frac{\sigma_{ij}}{r_{ij}^{\mathrm{PBC}}}\right)^6\right],\]
where $r_{ij}^{\mathrm{PBC}}$ is the distance between ions $i$ and $j$ evaluated using periodic boundary conditions. The direct Coulomb contribution inside the central cell was evaluated as
\[\mathcal{U}_{i}^{\mathrm{C},0}=\sum_{j\ne i}\frac{1}{4\piup\varepsilon_0}\frac{q_i q_j}{r_{ij}},\]
where $r_{ij}$ is the direct distance between particles $i$ and $j$ inside the original simulation cell.

To account for the electrostatic interaction with periodic copies, the simulation cell was explicitly replicated around the central box. The replicas were added shell by shell: shell 1 contains the nearest periodic images of the simulation cell, shell 2 contains the next outer layer, and so forth. For each shell, the Coulomb energy was obtained by summing the interaction between the selected ion in the central box and all atoms belonging to the replicated cells in that shell:
\[\mathcal{U}_{i}^{\mathrm{C},s}=\sum_{\text{periodic replicas in shell }s}\sum_{j}\frac{1}{4\piup\varepsilon_0}\frac{q_i q_j}{r_{ij}^{\mathrm{image}}}.\]
Here $r_{ij}^{\mathrm{image}}$ denotes the distance from ion $i$ to atom $j$ in a given periodic replica. The interaction of the selected ion with itself in the original simulation cell was excluded.

\begin{figure}[htbp]
\centering
\includegraphics[width=0.50\textwidth]{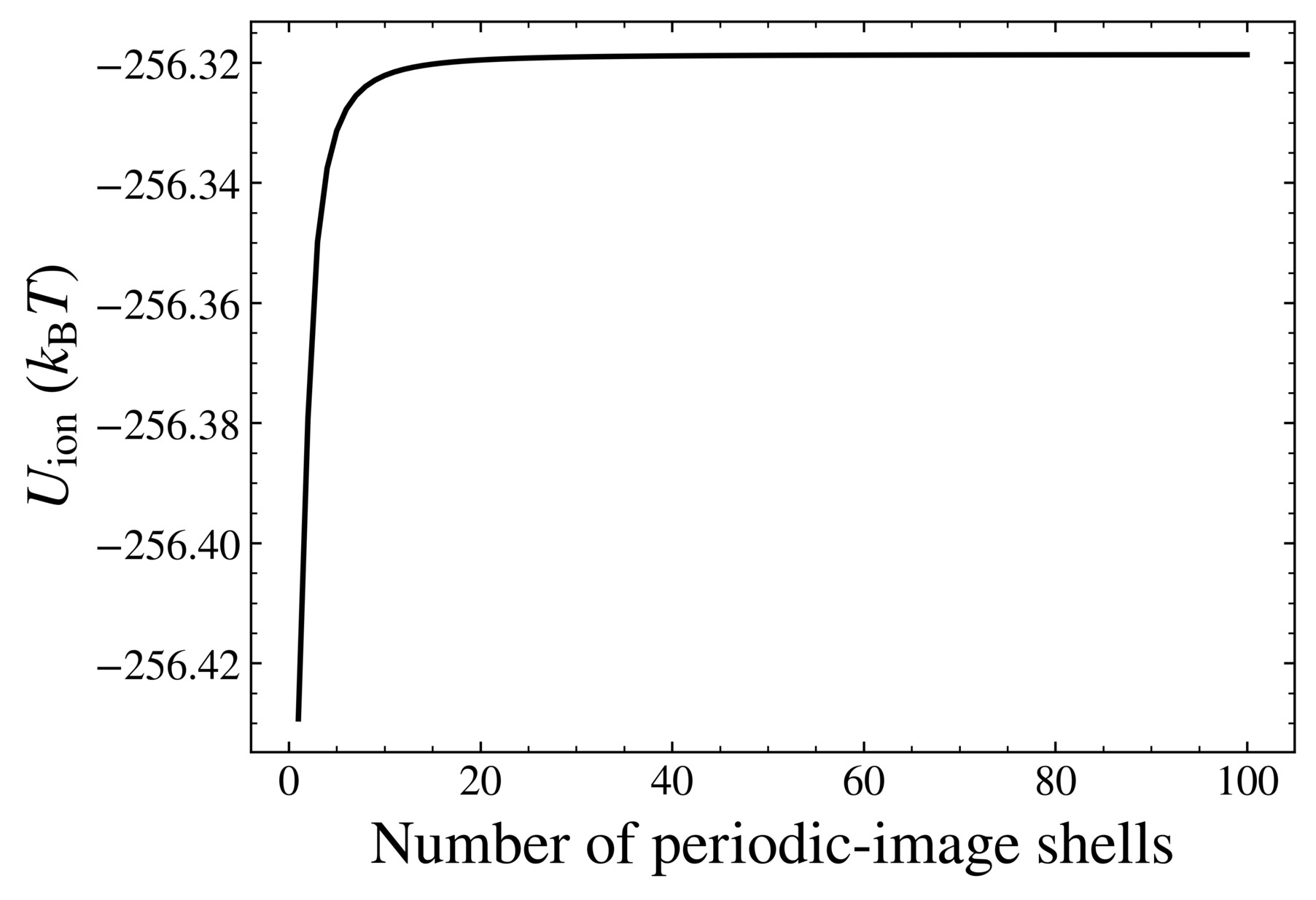}
\caption{Convergence of the cumulative interaction energy $\mathcal{U}_i(S)$ for a representative Cs ion as a function of the number of explicitly included periodic-image shells. The curve includes the Lennard-Jones contribution, the direct Coulomb interaction with atoms in the central simulation cell, and the shell-by-shell Coulomb interaction with periodic copies. The energy rapidly reaches the plateau, which justifies using 20 shells in the production calculations.}
\label{fig:app_Uion_shell_convergence}
\end{figure}

The convergence of the cumulative interaction energy was first tested up to $S=100$ periodic shells. A representative convergence curve for a single Cs ion in one MD configuration is shown in figure~\ref{fig:app_Uion_shell_convergence}. The total ion--crystal interaction energy rapidly approaches the plateau as the number of included shells increases. Since the value is already essentially converged on the scale relevant for the present bounds by approximately $S=20$, all production calculations of the single-ion interaction energies were performed using 20 periodic shells.

After summing all pairwise contributions for a selected ion, the result was multiplied by $1/2$ to account for the sharing of pair interaction energies between the two interacting ions and to avoid double counting. For each saved MD configuration, this procedure was applied to all ions of a given atomic species and then averaged over that species. The same calculation was repeated for a sample of 100 configurations taken every 1~ns from the equilibrium trajectory. The final single-ion interaction energy for species $\xi$ was computed as
\[U_{\xi}=\frac{1}{N_{\mathrm{snap}}}\sum_{t=1}^{N_{\mathrm{snap}}}\frac{1}{N_{\xi}}\sum_{i\in\xi}\mathcal{U}_{i}^{(t)}(S=20),\qquad N_{\mathrm{snap}}=100.\]

The resulting single-ion interaction energies were
\[U_{\mathrm{Br}}=-146.41\,k_{\mathrm{B}}T,\qquad U_{\mathrm{Cs}}=-128.06\,k_{\mathrm{B}}T,\qquad U_{\mathrm{Pb}}=-519.87\,k_{\mathrm{B}}T.\]
These values were then used to estimate the energetic bounds for the unknown quantity $f_c=f_{\mathrm{Cs}}+f_{\mathrm{Br}}$, following the procedure described in section~\ref{sec:nonstoich}.

\subsection{Five-layer slab consistency check}
\label{app:five_layer_slabs}

The main surface-free-energy analysis in the text was performed for three-layer slab models. To verify that the resulting near-equality of the top and side surface free energies is not an artefact of this particular slab thickness, we performed an additional calculation for thicker slab models containing five \ce{CsPbBr3} layers. The same force field, thermodynamic-integration protocol, bulk reference free energy, and nonstoichiometric surface-free-energy expression were used as in the main calculation.

\begin{figure}[htbp]
\centering
\includegraphics[width=0.47\textwidth]{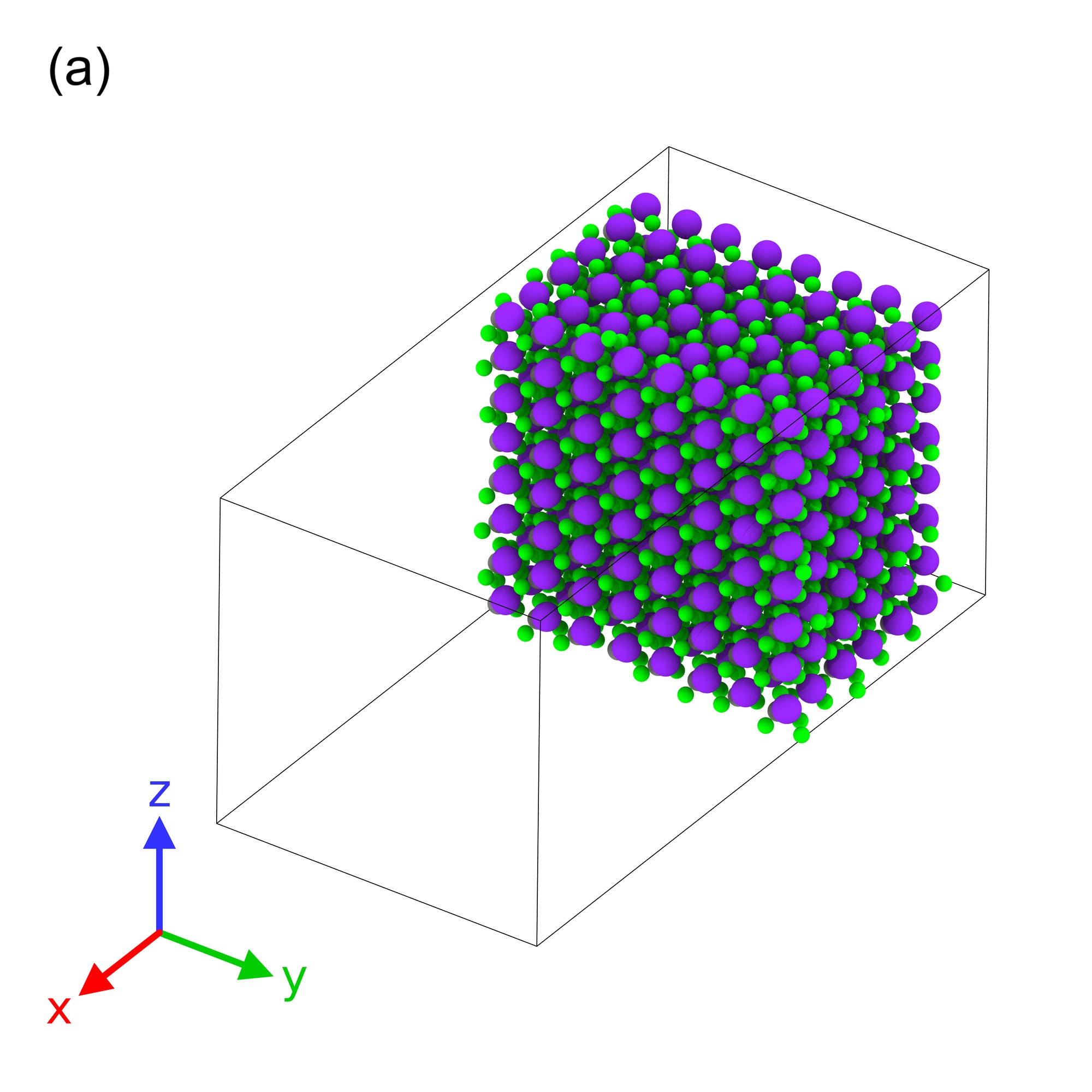}
\includegraphics[width=0.47\textwidth]{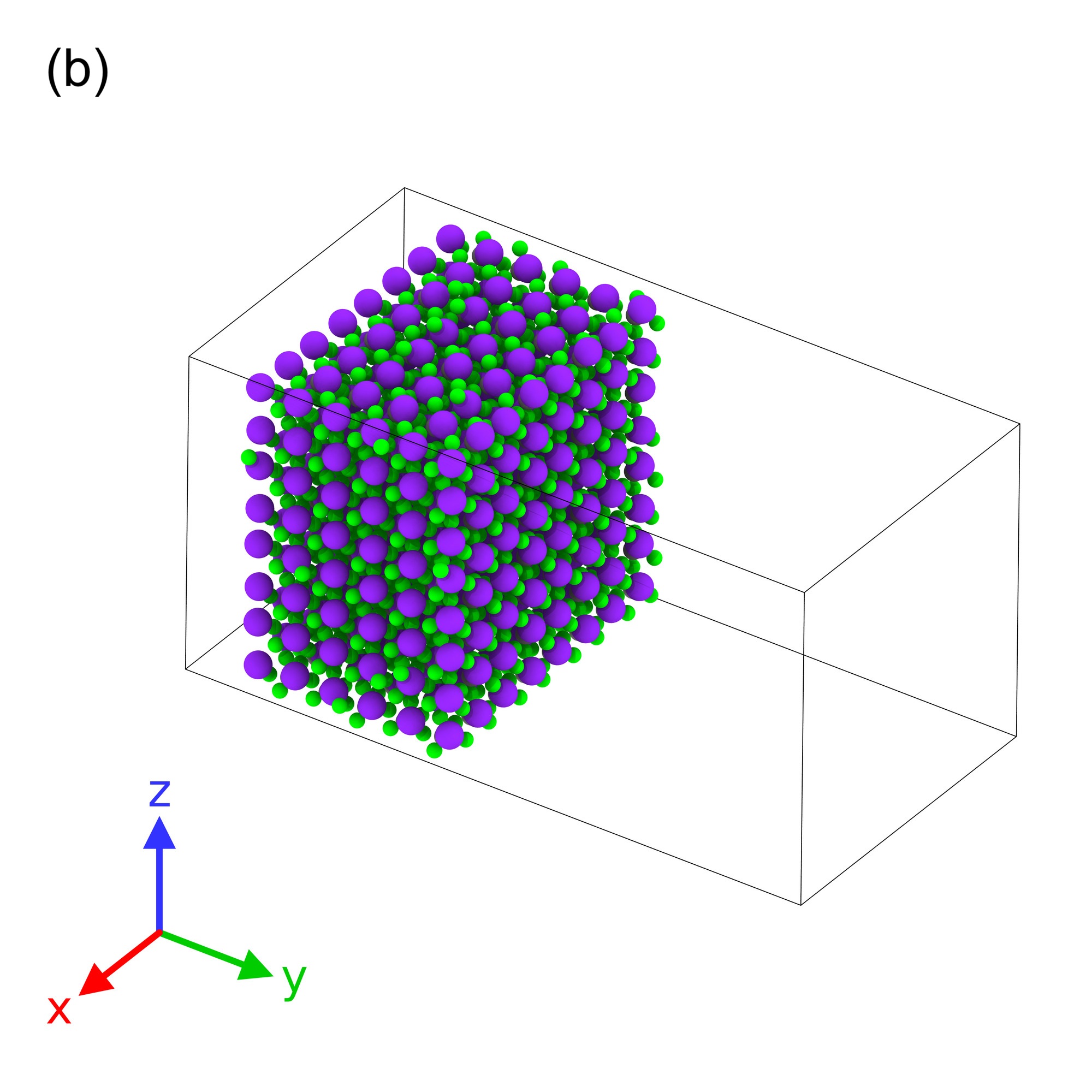}
\caption{(Colour online) Representative five-layer slab geometries exposing the top (a) and side (b) facets used for the slab-thickness consistency check.}
\label{fig:app_five_layer_structures}
\end{figure}

The five-layer top and side slabs used in this check are summarized in table~\ref{tab:app_five_layer_slabs}. The excess number of \ce{CsBr} units was determined directly from the slab composition and was used in the same thermodynamic-limit expression as in the main text.

\begin{table}[htbp]
\centering
\caption{Five-layer slab systems used as a consistency check of the surface-free-energy anisotropy.}
\label{tab:app_five_layer_slabs}
\begin{tabular}{lccccc}
\toprule
Facet & $N$ & $N_{\mathrm{Pb}}$ & $\Delta N_{\mathrm{CsBr}}$ & $A$, nm$^2$ & $F_{\mathrm{slab}}/A$, $k_{\mathrm{B}}T/\mathrm{nm}^2$ \\
\midrule
top  & 1728 & 320 & 64 & 21.9952 & $-16814.2831$ \\
side & 1728 & 320 & 64 & 22.0120 & $-16801.2960$ \\
\bottomrule
\end{tabular}
\end{table}

\begin{figure}[htb]
\centering

\begin{minipage}[t]{0.48\textwidth}
\vspace{0pt}
\centering
\includegraphics[width=\linewidth]{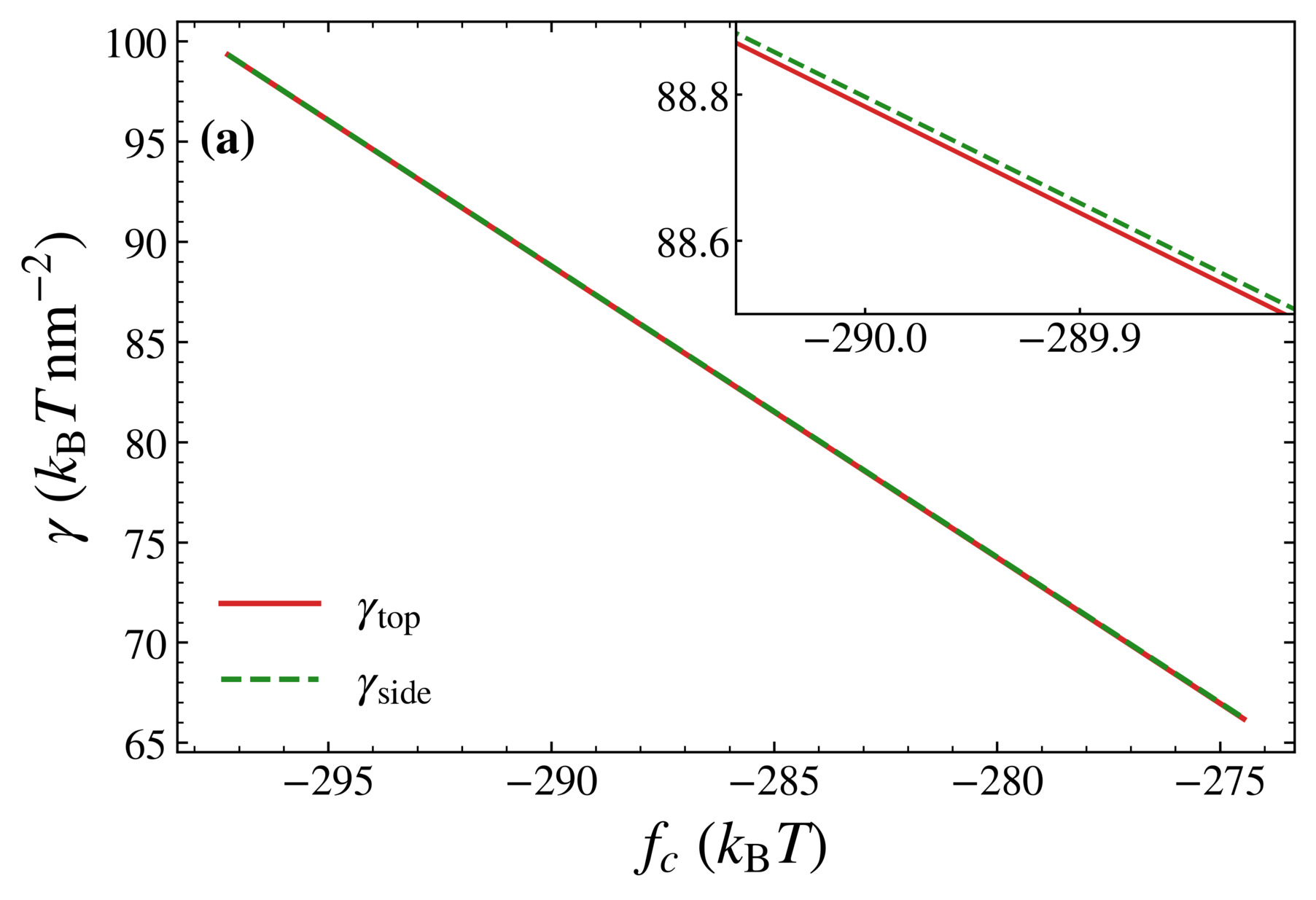}
\end{minipage}
\hfill
\begin{minipage}[t]{0.48\textwidth}
\vspace{0pt}
\centering
\includegraphics[width=\linewidth]{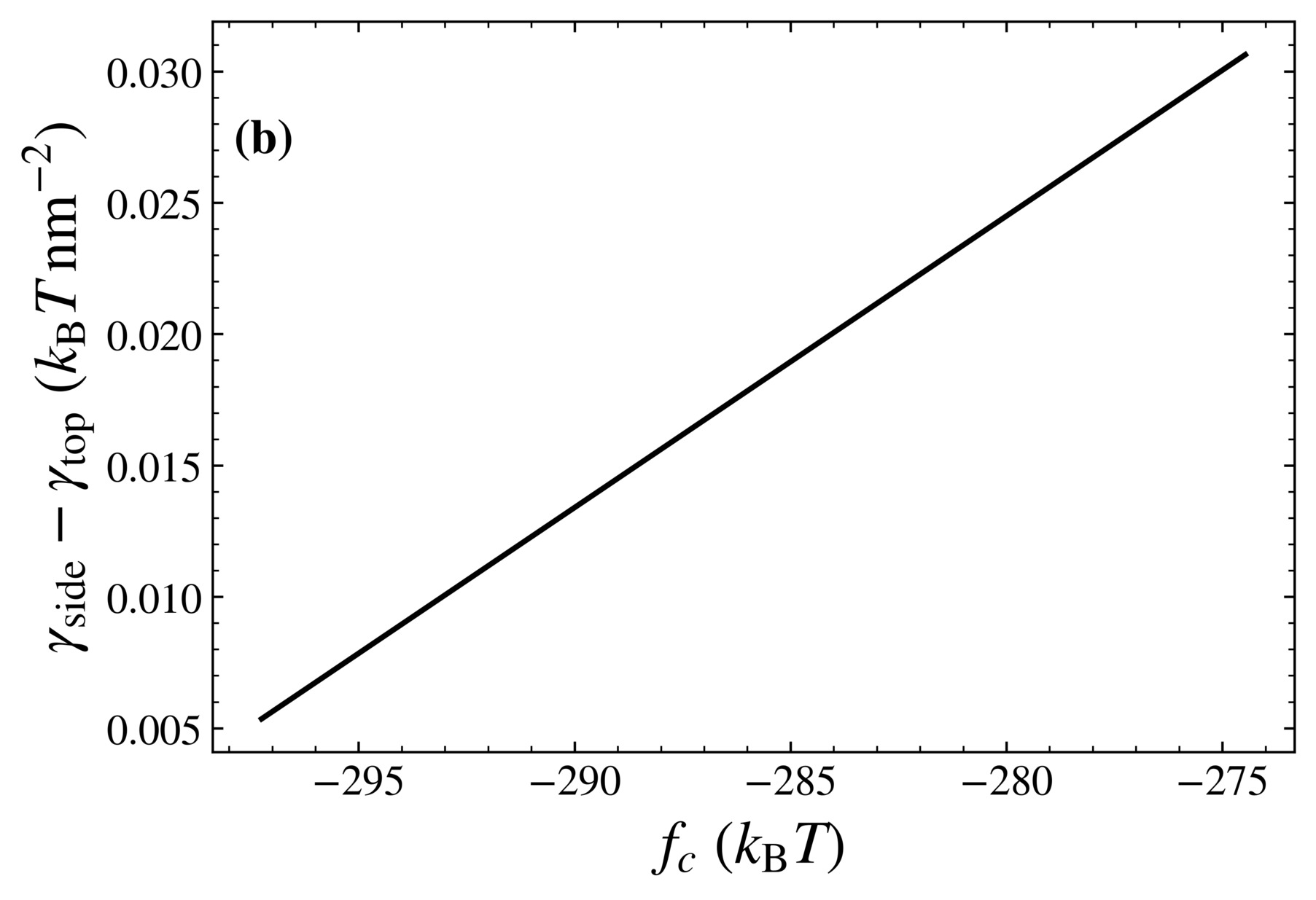}
\end{minipage}
\hfill
\begin{minipage}[t]{0.48\textwidth}
\vspace{0pt}
\centering
\includegraphics[width=\linewidth]{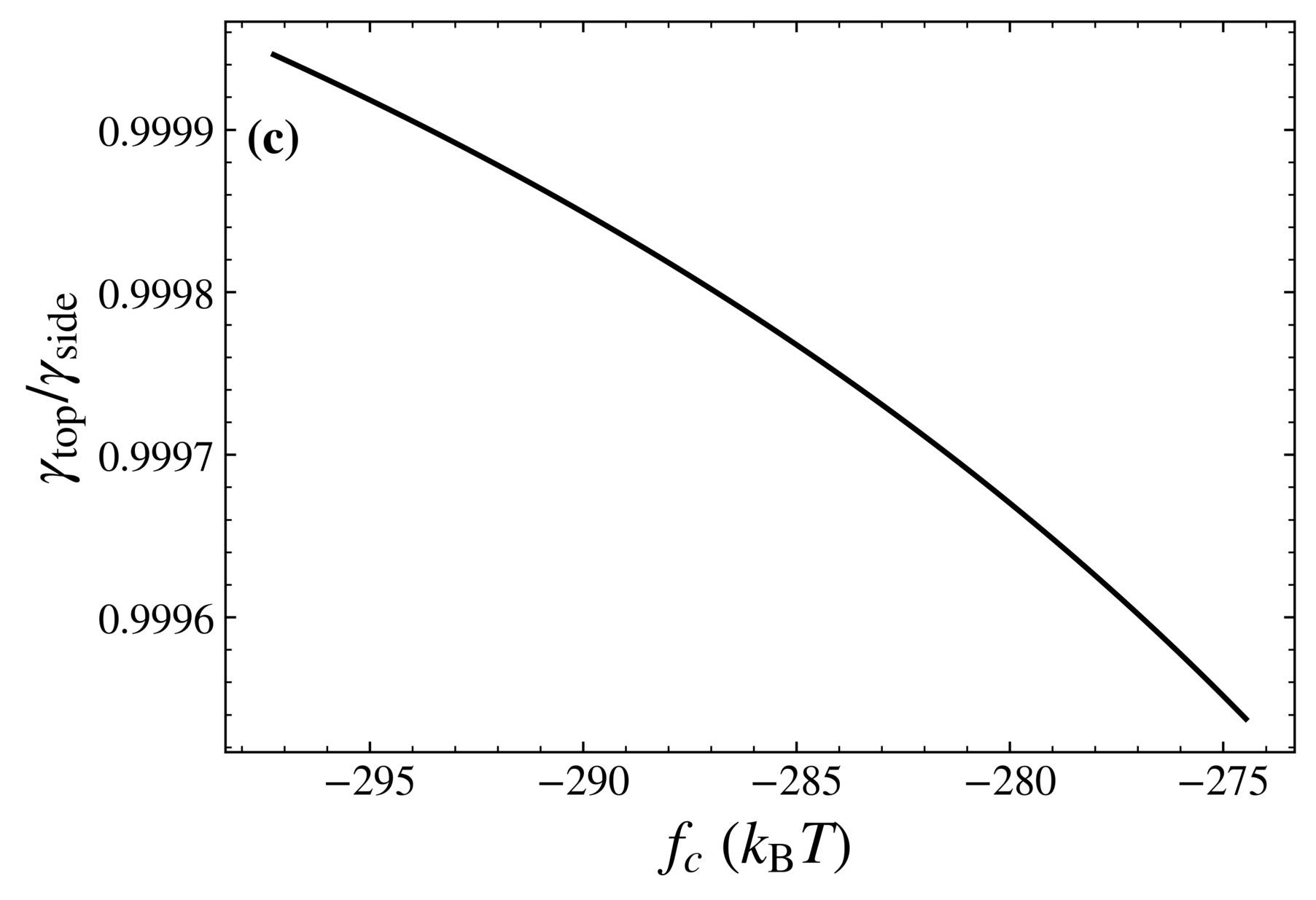}
\end{minipage}

\caption{(Colour online) Surface-free-energy anisotropy for the five-layer slabs. (a) Top and side surface free energies as functions of $f_c$. The inset in panel (a) magnifies a selected interval to distinguish the two curves. (b) Difference $\gamma_{\mathrm{side}}^{(5)}-\gamma_{\mathrm{top}}^{(5)}$. (c) Ratio $\gamma_{\mathrm{top}}^{(5)}/\gamma_{\mathrm{side}}^{(5)}$.}
\label{fig:app_five_layer_gamma}
\end{figure}

Using these data, the five-layer slab free energies were converted into surface free energies over the same allowed interval of $f_c$ as used in the main text. The resulting surface free energies, their difference, and their ratio are shown in figure~\ref{fig:app_five_layer_gamma}. The two surface free energies remain very close throughout the full interval of $f_c$, confirming that the weak top--side anisotropy is not specific to the three-layer slab geometry.

For the five-layer check, the ratio $\gamma_{\mathrm{top}}^{(5)}/\gamma_{\mathrm{side}}^{(5)}$ remains within $[0.99954,\,0.99995]$ over the full allowed range of $f_c$, and the difference $\gamma_{\mathrm{side}}^{(5)}-\gamma_{\mathrm{top}}^{(5)}$ remains below $0.031\,k_{\mathrm{B}}T/\mathrm{nm}^2$. This additional calculation supports the main conclusion that the intrinsic surface free energies of the bare top and side facets of \ce{CsPbBr3} are nearly equal. Therefore, the absence of a strong thermodynamic driving force for anisotropic growth is not a consequence of using the three-layer slab geometry, but persists for a thicker five-layer slab model.

\bibliographystyle{cmpj}
\bibliography{cspbbr3_surface_energy_v3}

\ukrainianpart

\title{Комп'ютерне моделювання поверхневої вільної енергії перовскіту {CsPbBr$_3$} } 

\author{
Т. Демчук\refaddr{aff1},
А. Стельмах\refaddr{aff3},
М. Копча\refaddr{aff1},
Р. Мельник\refaddr{aff1},
Я. Пацаган\refaddr{aff1},
М. Боднарчук\refaddr{aff2,aff3},
М. Коваленко\refaddr{aff2,aff3},
А. Баумкетнер\refaddr{aff1}
}

\addresses{
\addr{aff1}
Інститут фізики конденсованих систем ім. І.~Р.~Юхновського Національної академії наук України, вул. Свєнціцького, 1, 79011 Львів, Україна
\addr{aff2} Лабораторія тонких плівок і фотовольтаїки, Empa --- Швейцарські федеральні лабораторії матеріалознавства і технологій, Ueberlandstrasse~129, CH-8600 Дюбендорф, Швейцарія
\addr{aff3} Лабораторія неорганічної хімії, Департамент хімії та прикладних біологічних наук, Швейцарська вища технічна школа Цюриха (ETH Zürich), Vladimir-Prelog-Weg~1, CH-8093 Цюрих, Швейцарія
}

\makeukrtitle

\begin{abstract}
\tolerance=3000%

Ми визначили константи поверхневого натягу $\gamma_{\mathrm{top}}$ та $\gamma_{\mathrm{side}}$ для різних граней нанокристалів CsPbBr$_3$, використовуючи молекулярну динаміку та розрахунки абсолютної вільної енергії Гельмгольца. Об’ємні кристали та нестехіометричні слаби, з різними нееквівалентними CsBr-термінованими гранями, досліджено для кількох латеральних розмірів, а результати екстрапольовано до термодинамічної границі. Отримані значення поверхневої абсолютної вільної енергії лежать у межах 65--99~$k_{\rm B} T$~нм$^{-2}$ для обох граней. При цьому, різниця між $\gamma_{\mathrm{top}}$ та $\gamma_{\mathrm{side}}$ становила лише близько $10^{-2}~k_{\rm B} T$~нм$^{-2}$, що майже на три порядки менше за абсолютне значення. Такі малі різниці вимагали б поверхонь
гігантських розмірів для досягнення помітних відмінностей у повній вільній енергії, що свідчить про те, що поверхневий внесок
у скінченних нанокристалах завжди сприятиме кубічній геометрії.

\keywords нанокристали {CsPbBr$_3$}, поверхнева вільна енергія, метод кристала Ейнштейна, молекулярна динаміка, анізотропія граней
\end{abstract}

\end{document}